\documentclass[11pt]{article}
\usepackage[margin=0.9in]{geometry}
\usepackage{caption}
\usepackage{graphicx}
\usepackage{amsfonts}
\usepackage{amsmath}
\usepackage{amssymb}
\usepackage{url}
\usepackage{fancyhdr}
\usepackage{indentfirst}
\IfFileExists{ifsym.sty}{\usepackage[misc]{ifsym}}{\newcommand{\Letter}{\textnormal{Email}}}
\usepackage{enumerate}
\usepackage{tikz}
\usetikzlibrary {patterns,patterns.meta}
\usepackage{slashed}
\IfFileExists{dsfont.sty}{\usepackage{dsfont}}{\let\mathds\mathbf}
\usepackage[bottom]{footmisc}
\usepackage[colorlinks=true,citecolor=blue]{hyperref}
\usepackage{footnotehyper}
\usepackage{amsthm}
\usepackage{color}
\definecolor{r}{rgb}{1,0,0}
\usepackage{natbib}
\usepackage{comment}
\usepackage{capt-of}
\def\d{\mathrm{d}}
\def\laweq{\buildrel \mathrm{d} \over =}

\newcommand{\lst}{\le_{\rm st}}

\newcommand{\cov}{\mathrm{Cov}}
\newcommand{\VaR}{\mathrm{VaR}}

\newcommand{\E}{\mathbb{E}}

\newcommand{\IC}{\mathrm{IC}}
\newcommand{\ICstar}{\IC^{\ast}}

\newcommand{\R}{\mathbb{R}}

\newcommand{\p}{\mathbb{P}}

\newcommand{\one}{\mathbf{1}}
\newcommand{\id}{\mathds{1}}

\renewcommand{\ge}{\geqslant}
\renewcommand{\le}{\leqslant}
\renewcommand{\geq}{\geqslant}
\renewcommand{\leq}{\leqslant}
\renewcommand{\epsilon}{\varepsilon}

\renewcommand{\cdots}{\dots}

\theoremstyle{plain}
\newtheorem{theorem}{Theorem}

\newtheorem{lemma}{Lemma}
\newtheorem{proposition}{Proposition}
\theoremstyle{definition}
\newtheorem{definition}{Definition}
\newtheorem{example}{Example}

\theoremstyle{remark}

\newcommand{\cet}{\begin{center}}
\newcommand{\ecet}{\end{center}}

\usepackage{setspace}

\allowdisplaybreaks[1]

\begin{document}
\raggedbottom

\title{Conditional mean risk sharing\\for independent risks with infinite mean}
\author{Yuyu Chen\thanks{\scriptsize Department of Economics, University of Melbourne, Australia.\quad\Letter{} {\scriptsize\href{mailto:yuyu.chen@unimelb.edu.au}{\nolinkurl{yuyu.chen@unimelb.edu.au}}}}
\and Ziting Miao\thanks{\scriptsize Corresponding author. Department of Economics, University of Melbourne, Australia.\quad\Letter{} {\scriptsize\href{mailto:zitingm@student.unimelb.edu.au}{\nolinkurl{zitingm@student.unimelb.edu.au}}}}}
\date{}
\hypersetup{pdftitle={Conditional mean risk sharing for independent risks with infinite means},pdfauthor={Yuyu Chen and Ziting Miao}}
\renewcommand{\textasteriskcentered}{\ensuremath{\ast}}
\maketitle

\begin{abstract}
Conditional mean risk sharing assigns each participant the conditional expectation of their loss given the aggregate loss. In a pool of independent and infinite-mean losses that are not necessarily identically distributed, we show that conditional mean risk sharing can increase each participant's risk in usual stochastic order.  This relation holds for two inverted concave losses but may fail for three or more such losses. With additional log-concavity and unimodality conditions on the loss distribution, we establish the relation for inverted concave losses in an arbitrarily large pool. Moreover, 
 for a pool of iid inverted concave losses with unequal exposures, a participant with a larger exposure is allocated less per unit of exposure via conditional mean risk sharing almost surely. 

\textbf{Keywords}: Conditional mean risk sharing; stochastic order; infinite mean; inverted concave distribution
\end{abstract}

\section{Introduction}

Risk sharing mechanisms have been a central topic in insurance and finance. Among the various risk sharing mechanisms, conditional mean risk sharing (CMRS), introduced by \cite{DD}, has attracted considerable interest in recent years due to its desirable  properties and wide applicability in insurance and finance. Applications include peer-to-peer insurances \citep{DDR22}, tontines \citep{D19}, and blockchain mining rewards \citep{JKLW}. Beyond these applications, \cite{JKLW} characterize CMRS as the unique anonymized risk sharing rule via axioms. \cite{DR22} and \cite{BW} develop numerical methods for CMRS based on polynomial expansions and Laplace transforms, respectively.

Suppose that there are $n$ participants in a risk sharing pool and each participant faces an initial random loss $a_iX_i$ where $a_i>0$ is the exposure and $X_i$ is a nonnegative random variable. CMRS rule allocates participant $i$ the shared loss $m_i(S_{\boldsymbol a})=\E[a_iX_i\mid S_{\boldsymbol a}]$ where $S_{\boldsymbol a}=\sum_{j=1}^na_jX_j$ is the total loss in the pool and $\boldsymbol a=(a_1,\dots,a_n)$ is an exposure vector. If losses are integrable, \cite{DD} show that CMRS can reduce each participant's risk, meaning that $m_i(S_{\boldsymbol a}) \leq_{\rm cx} a_iX_i$ where  $\leq_{\rm cx}$ denotes convex order.\footnote{For integrable $X$ and $Y$,  $X$ is smaller than $Y$ in convex order, denoted by $X \leq_{\rm cx} Y$, if $\mathbb{E}[\phi(X)] \leq \mathbb{E}[\phi(Y)]$ for all convex functions $\phi:\mathbb{R}\to\mathbb{R}$ for which both expectations exist.} This inequality  implies that $m_i(S_{\boldsymbol a})$ and $a_iX_i$
have the same expectation but $a_iX_i$ is more variable than $m_i(S_{\boldsymbol a})$. Additionally, if losses are independent, adding an extra loss to the pool reduces each existing participant's CMRS allocation in convex order \citep{DR21B,DR23}. 



Over the past few decades, climate change and rapid technological innovation have contributed to the growing severity of extreme losses. In some cases, infinite-mean models provide the best fit to the observed loss distributions, such as natural disaster losses, cyber losses, and banking operational losses; see \citet{CW25} for a broader review. For infinite-mean losses, the benefit provided by CMRS may no longer hold; note that CMRS is  well defined even if losses are not integrable \citep{BW,MCL}.  \citet{DDGR} note that for iid infinite-mean Pareto losses $X_1,\dots,X_n$ with equal exposures, Theorem 1 of \cite{CEW} implies 
\begin{equation}
\label{cp}
a_iX_i\lst m_i(S_{\boldsymbol a})\qquad \text{for all }i\in[n],
\end{equation}
where $\le_{\rm st}$ denotes usual stochastic order (see Section \ref{sec:setup} for the definition). This means that any rational participant prefers $a_iX_i$ to $m_i(S_{\boldsymbol a})$. Hence, CMRS may incur a penalty in the strongest form of   commonly used  stochastic dominance relations; see \cite{L16} for applications of stochastic dominance
relations in decision making.

Relation \eqref{cp} is closely related to the recent development in linear risk sharing (LRS) penalty for infinite-mean losses. Indeed, for iid  losses  with equal exposures, $m_i(S_{\boldsymbol a})=S_{\boldsymbol a}/n$ and CMRS in \eqref{cp} becomes LRS. In general,  participant $i$ under LRS is allocated the loss $\sum_{j=1}^n w_jX_j$ with nonnegative weights $w_1,\dots,w_n$ satisfying $\sum_{j=1}^n w_j=a_i$, preserving each participant's total exposure.  \cite{CEW} establish  $a_iX_i\le_{\rm st}\sum_{j=1}^n w_jX_j$ for iid infinite-mean Pareto risks, and the relation has been studied in various settings \citep{ALO,MO25,M25,V25,CS26,CHSZ,CLW26,MCL}. In particular, \cite{CHSZ} establish the LRS penalty for iid inverted concave (IC) losses, which include Pareto and Fr\'echet losses with infinite mean. See \cite{CLW26} and \cite{ZZSH} for a review of the LRS penalty in  different settings.

For positively dependent and non-identically distributed risks, \citet{MCL} establish \eqref{cp} under the multiplicative background risk model in which the common risk factor belongs to the IC class. However, for independent risks, the conditions under which \eqref{cp} holds for arbitrary exposure vectors remain largely unexplored.

In this paper, we establish \eqref{cp} with arbitrary exposure weights for independent random losses that are  not necessarily identically distributed. In Theorem \ref{thm:CP_2}, we show \eqref{cp} for two participants with  IC risks. Example \ref{ex:ic-failure} shows that \eqref{cp} can fail for three or more independent IC risks. Given a pool of arbitrary size,  Theorem \ref{th:main} establishes \eqref{cp} for a subclass of inverted concave distributions, denoted by $\ICstar$. Besides inverted concavity, $\ICstar$ also requires that the distribution function is log-concave and the density is unimodal. Nevertheless, the extra conditions can be satisfied by common IC loss distributions. In a pool of iid IC losses, Theorem \ref{th:exposure-ranking} shows that participants with smaller exposures bear larger CMRS allocations per unit of exposure almost surely. Consequently, it suffices to verify \eqref{cp} for the participant with the largest exposure.




The remainder of the paper is organized as follows. Section \ref{sec:setup} introduces the CMRS penalty. Section \ref{sec:ic} establishes \eqref{cp} for two independent IC risks, and examines the ranking of allocations per unit of exposure within a fixed pool. Section \ref{sec:ICstar} introduces the subclass $\ICstar$, for which \eqref{cp} holds for independent risks in pools of any size. Section \ref{sec:main-proof} proves Theorem \ref{th:main}, and Section \ref{sec: conclusion} concludes. Appendix \ref{app:ic-failure} proves Example \ref{ex:ic-failure}, and Appendix \ref{app:ICstar-examples} verifies examples in Table \ref{tab:ICstar-examples}, which contains examples of $\ICstar$ distributions. Appendix \ref{app:lemma_4_5} proves Lemmas \ref{lem:comparisons} and \ref{lem:pool}, which are used in the proof of Theorem \ref{th:main}.  Appendix \ref{app:sim} describes the CMRS simulation procedure.

\subsection*{Notation and conventions}

For a positive integer $n$, write $[n]=\{1,\dots,n\}$. We use $\R_{++}=(0,\infty)$, $x\wedge y=\min\{x,y\}$, and $(x)_+=\max\{x,0\}$. The indicator of an event $A$ is denoted by $\one_A$. A positive random variable is strictly positive almost surely. Throughout, we use increasing and decreasing in the non-strict sense.
For a random variable $X$, we denote its distribution function by $F_X$, its survival function by $\bar F_X$, and its density by $f_X$; we omit the subscript when the distribution is clear. We write $X\laweq Y$ for equality in distribution.  The essential infimum of $X$ is defined by
$$
 \operatorname{ess\ inf}X=\sup\{x\in\R:F_X(x)=0\},
$$
with the convention $\sup\varnothing=-\infty$. For $u\in(0,1)$, the left quantile of $X$ is
$$
 Q_X(u)=\inf\{x\in\R:F_X(x)\ge u\}.
$$
We say that a property holds for $F_X$-almost every $x$ if it holds for all $x$ outside a Borel set $N\subseteq\R$ such that $\p(X\in N)=0$. 
\section{CMRS penalty}
\label{sec:setup}

Let $n\ge2$ be an integer. Suppose that $X_1,\dots,X_n$ are independent positive random variables and
$\boldsymbol a=(a_1,\dots,a_n)\in\R_{++}^n$ is an exposure vector. The risks $X_1,\dots,X_n$ need not be identically distributed. Consider a risk sharing pool with $n$ participants. 
Participant $i\in[n]$ contributes loss $a_iX_i$ to the pool. For each exposure vector $\boldsymbol a$, the aggregate loss of the pool and the \emph{conditional mean risk sharing (CMRS)} allocations are
$$
 S_{\boldsymbol a}=\sum_{j=1}^n a_jX_j\qquad \text{and} \qquad m_i(S_{\boldsymbol a})=\E[a_iX_i\mid S_{\boldsymbol a}],\qquad i\in[n].
$$
That is, $m_i(S_{\boldsymbol a})$ is allocated to participant $i$ after risk sharing.  For a fixed $\boldsymbol a$, we write $m_i(s)$ for the CMRS allocation at a realized total loss $S_{\boldsymbol a}=s$. Following \citet{MCL}, if risks have infinite means, we define
$$
 m_i(S_{\boldsymbol a})
 :=\lim_{k\to\infty}\E\big[(a_iX_i)\wedge k\mid S_{\boldsymbol a}\big],
 \qquad i\in[n].
$$
By the monotone convergence theorem, $m_i(S_{\boldsymbol a})$ is well defined. As $X_1,\dots,X_n$ are positive, $0\le m_i(S_{\boldsymbol a})\le S_{\boldsymbol a}$ and $\sum_{i=1}^n m_i(S_{\boldsymbol a})=S_{\boldsymbol a}$ almost surely.

For two random variables $X$ and $Y$, we say $X$ is less than $Y$ in \emph{(usual) stochastic order}, denoted by  $X\lst Y$, if  $\bar F_X(x)\le\bar F_Y(x)$ for all $x\in\R$. Any rational decision maker will prefer a smaller risk in stochastic order.
For positive random variables $X_1,\dots,X_n$, we say that $(X_1,\dots,X_n)$ satisfies the \emph{CMRS penalty} if
\begin{equation}\tag*{\textcolor{red}{\textnormal{(CP)}}}\label{pen}
 a_iX_i\lst m_i(S_{\boldsymbol a})\qquad\text{for all }i\in[n]\text{ and }\boldsymbol a\in\R_{++}^n.
\end{equation}
Value-at-Risk (VaR) is a regulatory risk measure used in the insurance sector. The VaR of $X$ at level $p\in (0,1)$ is defined as the left  inverse function of $F_X$, that is,
\begin{equation*}
\VaR_{p}(X)= Q_X(p)=\inf\{x\in\R:F_X(x)\geq p\}.
\end{equation*} 
Note that $X\le_{\rm st}Y$ if and only if $\VaR_p(X)\le \VaR_p(Y)$ for all $p\in(0,1)$. The following proposition shows that \ref{pen} cannot hold for independent and absolutely continuous  risks that have  finite means.

\begin{proposition}
Suppose that $X_1,\dots,X_n$ are independent positive random variables such that $(X_1,\dots,X_n)$ satisfies \ref{pen}. If $\E[X_i]<\infty$ for some $i\in[n]$, then
$a_iX_i=m_i(S_{\boldsymbol a})$ almost surely for every
$\boldsymbol a\in\R_{++}^n$.
Consequently, if $X_1,\dots,X_n$ have densities, then $\E[X_i]=\infty$ for all $i\in[n]$.
\end{proposition}
\begin{proof}
Fix $\boldsymbol a\in\R_{++}^n$ and $i\in[n]$. If $\E[X_i]<\infty$, the tower property gives $\E[a_iX_i]=\E[m_i(S_{\boldsymbol a})]<\infty$. By \ref{pen} and equality of the finite means, $a_iX_i\laweq m_i(S_{\boldsymbol a})$ \citep[Theorem 1.A.8]{SS}. Conditional Jensen's inequality gives $e^{-m_i(S_{\boldsymbol a})}\le\E\big[e^{-a_iX_i}\mid S_{\boldsymbol a}\big]$ almost surely. Moreover, as $a_iX_i\laweq m_i(S_{\boldsymbol a})$,
$$
 \E\!\left[\E\big[e^{-a_iX_i}\mid S_{\boldsymbol a}\big]\right]
 =\E\big[e^{-a_iX_i}\big]
 =\E\big[e^{-m_i(S_{\boldsymbol a})}\big].
$$
By the strict convexity of $x\mapsto e^{-x}$, equality in
conditional Jensen's inequality implies that
$a_iX_i=m_i(S_{\boldsymbol a})$ almost surely.

Now suppose that $X_1,\dots,X_n$ have densities. Then $Y=S_{\boldsymbol a}-a_iX_i$ has a density and is independent of $a_iX_i$. Hence $(S_{\boldsymbol a},a_iX_i)$ has joint density $(s,x)\mapsto f_Y(s-x)f_{a_iX_i}(x)$. By Fubini's theorem,
\begin{align*}
 \p\big(a_iX_i=m_i(S_{\boldsymbol a})\big)
 =\int_{\R}\int_{\R}\one_{\{x=m_i(s)\}}
   f_Y(s-x)f_{a_iX_i}(x)\d x\d s=0.
\end{align*}
 Thus $\E[X_i]=\infty$ for every $i\in[n]$.
\end{proof}

\section{CMRS penalty for inverted concave risks}\label{sec:ic}

In this section, we first introduce the class of inverted concave risks and show that \ref{pen} holds for two independent inverted concave risks.  A counterexample shows that \ref{pen} can fail for three participants even when the inverted concave risks are iid.

\begin{definition}
Let $X$ be a nonnegative random variable.
We say that $X$ or $F_X$ is \emph{inverted concave (IC)}, denoted by $X\in\IC$, if $t\mapsto\bar F(1/t)$ is concave on $(0,\infty)$.
\end{definition}

In the original definition of IC risks, \citet{CHSZ} require $\operatorname{ess\ inf}X=0$. Here we allow $\operatorname{ess\ inf}X>0$. The IC class contains various extremely heavy-tailed distributions, all with infinite mean. Some examples can be found in Table \ref{tab:ICstar-examples}. By concavity, every positive IC risk is absolutely continuous.  Thus a positive risk $X\in\IC$ if and only if $X$ has a density $f$ such that $x^2f(x)$ is increasing  on $(0,\infty)$ \citep[Proposition 2]{CHSZ}. Then for $x>0$,  we have
\begin{equation}\label{eq:ic-tail}
      \bar F(x)=\int_x^\infty f(v)\d v
      \ \ge\ x^2 f(x)\int_x^\infty v^{-2}\d v=xf(x).
\end{equation}
This inequality will be useful in the proofs.

For iid IC risks $X_1,\dots,X_n$ with equal exposures, exchangeability and full allocation give $m_i(S_{\boldsymbol a})=S_{\boldsymbol a}/n$. Then Theorem 1 of \cite{CHSZ} gives 
$$a_iX_i\lst m_i(S_{\boldsymbol a}),\qquad i\in[n].$$
We will show this inequality for two independent and non-identically distributed IC risks with arbitrary exposures, that is, the penalty \ref{pen}. 

The following lemma gives a useful  sufficient condition for \ref{pen}. 
\begin{lemma}
\label{lem:quantile}
Suppose that $X_1,\dots,X_n$ are positive random variables. Fix $\boldsymbol a\in\R_{++}^n$ and $i\in[n]$. Suppose that $F_{S_{\boldsymbol a}}$ is continuous. If
\begin{equation}\label{goal}
 m_i(s)\ge Q_{a_iX_i}(F_{S_{\boldsymbol a}}(s))
 \qquad\text{for }F_{S_{\boldsymbol a}}\text{-almost every }s,
\end{equation}
then $a_iX_i\lst m_i(S_{\boldsymbol a})$. If $m_i$ is increasing, \eqref{goal} is also necessary for this comparison.
In particular, if $F_{S_{\boldsymbol a}}$ is continuous for every $\boldsymbol a\in\R_{++}^n$ and \eqref{goal} holds for every such $\boldsymbol a$ and $i\in[n]$, then $(X_1,\dots,X_n)$ satisfies \ref{pen}.
\end{lemma}
\begin{proof}
Since $F_{S_{\boldsymbol a}}$ is continuous, $U=F_{S_{\boldsymbol a}}(S_{\boldsymbol a})$ is uniform on $(0,1)$. By \eqref{goal}, $m_i(S_{\boldsymbol a})\ge Q_{a_iX_i}(U)$ almost surely. Since $Q_{a_iX_i}(U)\laweq a_iX_i$, we have $a_iX_i\lst m_i(S_{\boldsymbol a})$  \citep[Theorem 1.A.1]{SS}. Conversely, if $a_iX_i\lst m_i(S_{\boldsymbol a})$ and $m_i$ is increasing, then
$$
 F_{a_iX_i}(m_i(s))\ge F_{m_i(S_{\boldsymbol a})}(m_i(s))\ge F_{S_{\boldsymbol a}}(s).
$$
The last inequality follows from $\{S_{\boldsymbol a}\le s\}\subseteq\{m_i(S_{\boldsymbol a})\le m_i(s)\}$. Thus \eqref{goal} follows from the definition of the left quantile.
\end{proof}

\begin{theorem}
\label{thm:CP_2}
Suppose that $X_1,X_2\in\IC$ are independent and positive. Then $(X_1,X_2)$ satisfies \ref{pen}.
\end{theorem}
\begin{proof}
Fix $\boldsymbol a=(a_1,a_2)\in\R_{++}^2$. It suffices to show that
$$
 F_{a_1X_1}(m_1(s))-F_{S_{\boldsymbol a}}(s)>0
 \qquad\text{for }F_{S_{\boldsymbol a}}\text{-almost every }s.
$$
Indeed, this inequality implies \eqref{goal} for the first participant by the definition of the left quantile. Interchanging the indices gives \eqref{goal} for the second participant. Thus \ref{pen} follows from Lemma \ref{lem:quantile}.

For $s>0$ such that $0<f_{S_{\boldsymbol a}}(s)<\infty$ and $0<m<s$, independence gives
\begin{align*}
 F_{a_1X_1}(m)-F_{S_{\boldsymbol a}}(s)
 &=\int_0^m f_{a_1X_1}(x)\d x
   -\int_0^s f_{a_1X_1}(x)F_{a_2X_2}(s-x)\d x\\
 &=\int_0^m f_{a_1X_1}(x)\big(1-F_{a_2X_2}(s-x)\big)\d x
   -\int_m^s f_{a_1X_1}(t)F_{a_2X_2}(s-t)\d t\\
 &=\int_0^m f_{a_1X_1}(x)\bar F_{a_2X_2}(s-x)\d x
   -\int_m^s\int_0^{s-t} f_{a_1X_1}(t)f_{a_2X_2}(y)\d y\d t\\
 &=\int_0^m f_{a_1X_1}(x)\bar F_{a_2X_2}(s-x)\d x
   -\int_m^s\int_t^s f_{a_1X_1}(t)f_{a_2X_2}(s-x)\d x\d t\\
 &=\int_0^m f_{a_1X_1}(x)\bar F_{a_2X_2}(s-x)\d x
   -\int_m^s\left(\int_m^x f_{a_1X_1}(t)\d t\right)f_{a_2X_2}(s-x)\d x\\
 &\ge\int_0^m f_{a_1X_1}(x)\bar F_{a_2X_2}(s-x)\d x
   -\int_m^s x^2 f_{a_1X_1}(x)\left(\int_m^x t^{-2}\d t\right)f_{a_2X_2}(s-x)\d x\\
 &=\int_0^m f_{a_1X_1}(x)\bar F_{a_2X_2}(s-x)\d x
   -\frac1m\int_m^s x(x-m)f_{a_1X_1}(x)f_{a_2X_2}(s-x)\d x\\
 &\ge\int_0^m(s-x)f_{a_1X_1}(x)f_{a_2X_2}(s-x)\d x
   -\frac1m\int_m^s x(x-m)f_{a_1X_1}(x)f_{a_2X_2}(s-x)\d x.
\end{align*}
The first inequality follows from the fact that $x^2 f_{a_1X_1}(x)$ is increasing on $(0,\infty)$ since $a_1X_1\in\IC$.
The second inequality follows from \eqref{eq:ic-tail} since $a_2X_2\in\IC$.

Write $w(x)=f_{a_1X_1}(x)f_{a_2X_2}(s-x)$ and take $m=m_1(s)$. We have
\begin{align*}
 F_{a_1X_1}(m_1(s))-F_{S_{\boldsymbol a}}(s)
 &\ge\int_0^{m_1(s)}(s-x)w(x)\d x
   -\frac{1}{m_1(s)}\int_{m_1(s)}^s x\big(x-m_1(s)\big)w(x)\d x\\
 &>\frac{s}{m_1(s)}\int_0^{m_1(s)}\big(m_1(s)-x\big)w(x)\d x
   -\frac{s}{m_1(s)}\int_{m_1(s)}^s\big(x-m_1(s)\big)w(x)\d x\\
 &=\frac{s}{m_1(s)}\int_0^s\big(m_1(s)-x\big)w(x)\d x=0,
\end{align*}
where the last equality follows from
\begin{equation*}\label{conv}
 m_1(s)=\frac{\int_0^s x f_{a_1X_1}(x)f_{a_2X_2}(s-x)\d x}
                   {\int_0^s f_{a_1X_1}(x)f_{a_2X_2}(s-x)\d x}=\frac{\int_0^s x w(x)\d x}
                   {\int_0^s w(x)\d x}.
\end{equation*}
See \cite{BW} for this formula for risks without moment assumptions.
\end{proof}

The following example shows that \ref{pen} does not generally hold for a pool with more than two IC risks, even when they are iid. The proof of the example is given in Appendix \ref{app:ic-failure}.

\begin{example}[A counterexample with three IC risks]\label{ex:ic-failure}
Let $P$ follow the Pareto distribution of Type I, with $\p(P>x)=1/x$ for $x\ge1$. Fix $p=0.001$ and $\epsilon=10^{-6}$. Take $X_1,X_2,X_3$ to be independent copies of $X=BP$, where $B$ is independent of $P$ and takes $1$ and $\epsilon$ with probabilities $1-p$ and $p$, respectively. We have $X_1,X_2,X_3\in\IC$ since $\bar F_X(1/t)=(1-p)\min\{t,1\}+p\min\{\epsilon t,1\}$ is concave.
For $\boldsymbol a=(100,1,1)$, we have
\begin{equation}\label{eq:ic-reversal}
 \p(m_1(S_{\boldsymbol a})<100)\ge p>p(1-\epsilon)=\p(100X_1<100).
\end{equation}
Thus \ref{pen} does not hold for $(X_1,X_2,X_3)$.
\end{example}

When $X_1,\dots,X_n$ are iid IC risks, we are able to rank the CMRS allocations per unit of exposure. For participant $i\in[n]$, the CMRS allocation per unit of exposure is $m_i(S_{\boldsymbol a})/a_i$.

\begin{theorem}
\label{th:exposure-ranking}
Let $X_1,\dots,X_n\in\IC$ be iid and positive. For all $\boldsymbol a=(a_1,\dots,a_n)\in\R_{++}^n$ with $a_1\le\cdots\le a_n$, we have
$$
 \frac{m_1(S_{\boldsymbol a})}{a_1}\ge\frac{m_2(S_{\boldsymbol a})}{a_2}
 \ge\cdots\ge\frac{m_n(S_{\boldsymbol a})}{a_n}\qquad\text{almost surely}.
$$
\end{theorem}

\begin{proof}
Fix $i,j\in[n]$ with $i<j$. Write $R=S_{\boldsymbol a}-a_iX_i-a_jX_j$. Let $f$ denote the density of $X_i$ and $X_j$.
For any bounded nonnegative measurable function $h:[0,\infty)\to[0,\infty)$ such that, there exists some $K>0$, $h(s)=0$ for all $s>K$, exchangeability of $X_i$ and $X_j$ and independence of $R$ give
\begin{align*}
 \E[(X_i-X_j)h(S_{\boldsymbol a})]
 =\E[(X_i-X_j)_+h(a_iX_i+a_jX_j+R)]-\E[(X_i-X_j)_+h(a_jX_i+a_iX_j+R)].
\end{align*}
Since $R\ge0$ and $a_i\le a_j$, both $h$ in the above equation will be 0 if $X_i>K/a_i$. As $(X_i-X_j)_+\le X_i$,  $(X_i-X_j)_+h(a_iX_i+a_jX_j+R)\le (K/a_i)\sup_{s\ge0}h(s)$. Hence both expectations are finite. Let $W=(a_i+a_j)X_j+R$ and $c=a_j/a_i\ge1$. By independence and exchangeability of $X_i$ and $X_j$, we have
\begin{align*}
 \E[(X_i-X_j)h(S_{\boldsymbol a})]
 &=\E\left[\int_{X_j}^\infty (x-X_j)\big(h(a_i x+a_jX_j+R)-h(a_j x+a_iX_j+R)\big)f(x)\d x\right]\\
 &=\E\left[\int_0^\infty u h(W+a_i u)f(X_j+u)\d u-\int_0^\infty t h(W+a_j t)f(X_j+t)\d t\right]\\
 &=\E\left[\int_0^\infty c^2t h(W+a_j t)f(X_j+ct)\d t-\int_0^\infty t h(W+a_j t)f(X_j+t)\d t\right]\\
 &=\E\left[\int_0^\infty t h(W+a_j t)\big[c^2f(X_j+ct)-f(X_j+t)\big]\d t\right].
\end{align*}
By inverted concavity, $x^2f(x)$ is increasing on $(0,\infty)$. Hence for all $y,t>0$,
$$
 c^2f(y+ct)\ge
 \left(\frac{c(y+t)}{y+ct}\right)^2 f(y+t)
 \ge f(y+t).
$$
Thus $\E[(X_i-X_j)h(S_{\boldsymbol a})]\ge0$.

For each $K>0$, take $h$ to be the indicator of $\left\{s\in[0,K]:m_i(s)/a_i<m_j(s)/a_j\right\}$.
Since $X_i h(S_{\boldsymbol a})\le K/a_i$ and $X_j h(S_{\boldsymbol a})\le K/a_j$, both random variables are integrable. We have
\begin{align*}
 0\le\E[(X_i-X_j)h(S_{\boldsymbol a})]
 &=\E\big[\E[(X_i-X_j)h(S_{\boldsymbol a})\mid S_{\boldsymbol a}]\big]\\
 &=\E\big[\big(\E[X_i\mid S_{\boldsymbol a}]-\E[X_j\mid S_{\boldsymbol a}]\big)h(S_{\boldsymbol a})\big]\\
 &=\E\left[\left(\frac{m_i(S_{\boldsymbol a})}{a_i}-\frac{m_j(S_{\boldsymbol a})}{a_j}\right)h(S_{\boldsymbol a})\right]\le0.
\end{align*}
By the definition of $h$, the random variable
$$
 \left(\frac{m_i(S_{\boldsymbol a})}{a_i}-\frac{m_j(S_{\boldsymbol a})}{a_j}\right)h(S_{\boldsymbol a})
$$
is nonpositive and is strictly negative whenever $h(S_{\boldsymbol a})=1$. Since its expectation is zero, it must be zero almost surely. Thus, for every $K>0$,
$$
 \p\left(S_{\boldsymbol a}\le K,\;\frac{m_i(S_{\boldsymbol a})}{a_i}<\frac{m_j(S_{\boldsymbol a})}{a_j}\right)
 =\p(h(S_{\boldsymbol a})>0)=0.
$$
The monotone convergence theorem gives
\begin{align*}
 \p\left(\frac{m_i(S_{\boldsymbol a})}{a_i}<\frac{m_j(S_{\boldsymbol a})}{a_j}\right)
 =\lim_{K\to\infty}\p\left(S_{\boldsymbol a}\le K,\;\frac{m_i(S_{\boldsymbol a})}{a_i}<\frac{m_j(S_{\boldsymbol a})}{a_j}\right)=0.
\end{align*}
The proof is complete.
\end{proof}

For each exposure vector, it suffices to check the comparison in \ref{pen} for a participant with the largest exposure. Indeed, after relabelling so that $a_1\le\cdots\le a_n$,  and by Theorem \ref{th:exposure-ranking}, $m_i(S_{\boldsymbol a})/a_i\ge m_n(S_{\boldsymbol a})/a_n$ almost surely for all $i\in[n]$. Hence $a_nX_n\lst m_n(S_{\boldsymbol a})$ implies $a_iX_i\lst m_i(S_{\boldsymbol a})$ for all $i\in[n]$.

\begin{example}
Consider a pool of $n=3$ participants with a total exposure of $1$. The participants have initial exposures $a_1=0.2$, $a_2=0.3$, and $a_3=0.5$. Participant $i$ has an initial loss of $a_iX_i$, and the total loss of the pool is $S=\sum_{i=1}^{3}a_iX_i=0.2X_1+0.3X_2+0.5X_3$. We simulate $R=10^8$ independent realizations of $(X_1,X_2,X_3)$, where $X_i$ are iid Pareto Type II risks with $\alpha=0.8$; see Table \ref{tab:ICstar-examples} for the Pareto Type II distribution function. The detailed simulation procedure for CMRS is provided in Appendix \ref{app:sim}.

Figure \ref{fig:thm_2} illustrates two main findings. First, at each probability level $p$ considered, the estimated VaR of the normalized CMRS allocation $m_i(S_{\boldsymbol a})/a_i$ decreases as the initial exposure $a_i$ increases from participant 1 to participant 3, consistent with Theorem \ref{th:exposure-ranking}. Second, for all three participants, the estimated VaR of the normalized CMRS exceeds that of the underlying risk $X_i$, consistent with \ref{pen}. Since $X_i$ are iid, their estimated VaR curves nearly coincide. As the probability level $p$ increases, the gap between the two estimated VaR curves narrows, suggesting that the relative CMRS penalty per unit of exposure becomes less pronounced towards the upper tail of the loss distribution.

\begin{figure}[htbp]
\centering
\includegraphics[width=1\textwidth]{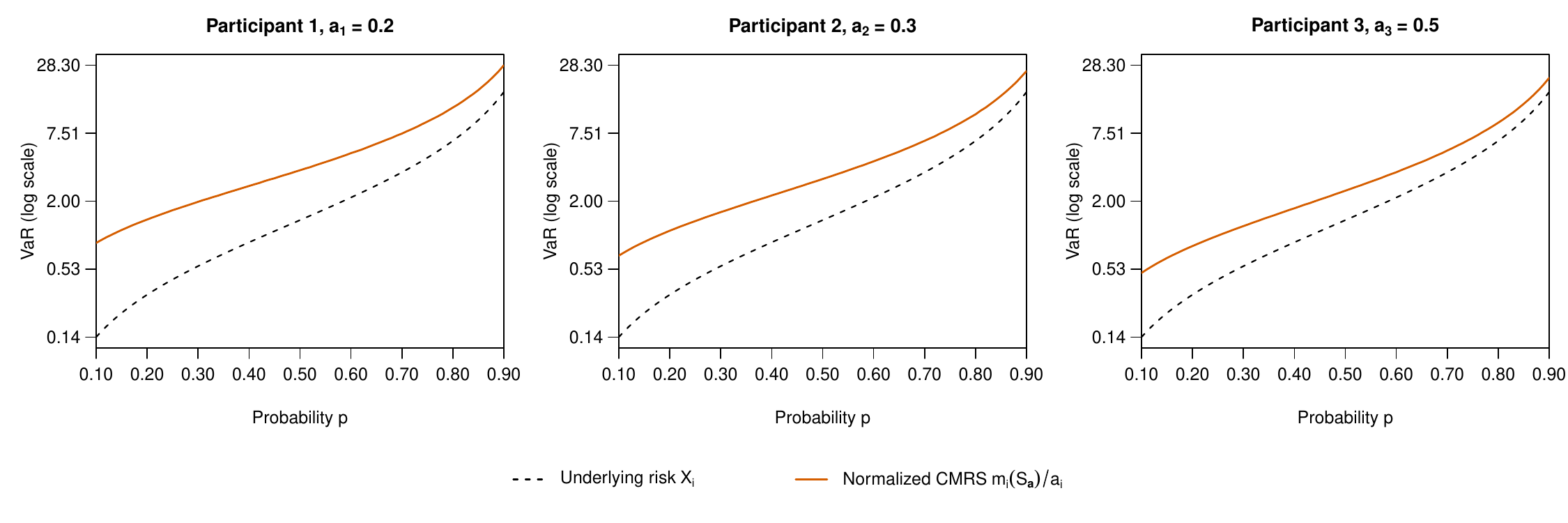}
\captionsetup{font=small}
\caption{Simulated VaR$_p$ of the underlying risk $X_i$ and normalized CMRS allocation $m_i(S_{\boldsymbol a})/a_i$ for participant 1 (left), participant 2 (middle) and participant 3 (right) under the iid Pareto Type II $(0.8)$ model, for $p\in[0.1,0.9]$.}
\label{fig:thm_2}
\end{figure}
\end{example}

\section{CMRS penalty for a subclass of  inverted concave risks}\label{sec:ICstar}

Example \ref{ex:ic-failure} shows that the CMRS penalty
\ref{pen} can fail even for three iid IC risks.
In this section, we introduce a subclass $\ICstar$ of $\IC$ risks
and establish \ref{pen} for independent $\ICstar$ risks
regardless of the size of the pool.   Although $\ICstar$ is a proper subclass of $\IC$, the two classes coincide within each of the distribution families listed in Table \ref{tab:ICstar-examples}. That is, the extra assumptions of $\ICstar$ do not impose additional parameter restrictions on these distribution families. 

Let $X$ be a positive random variable with distribution function $F$, density $f$ and lower endpoint $\ell=\operatorname{ess\ inf}X$.
The distribution function $F$ is \emph{log-concave} if $\log F$ is concave on $(\ell,\infty)$.
The density $f$ is \emph{unimodal} if, for some $c\in[\ell,\infty)$, $f$ is increasing on $(\ell,c)$ and decreasing on $(c,\infty)$. 

\begin{definition}
Let $X$ be a positive random variable with distribution function $F$ and density $f$.
We say that $X$ or $F$ belongs to the class $\ICstar$, denoted by $X\in\ICstar$, if $X\in\IC$, $F$ is log-concave, and $f$ is unimodal.
\end{definition}

We present our main result in the following. Its proof  is contained in Section \ref{sec:main-proof}. 
\begin{theorem}
\label{th:main}
Suppose that $X_1,\dots,X_n\in\ICstar$ are independent. Then $(X_1,\dots,X_n)$ satisfies \ref{pen}.
\end{theorem}

\begin{example}
Consider another pool of $n=3$ participants, each with an initial exposure of $a_i=1$. Participant $i$'s initial loss is $X_i$, and the total pool loss is $S=X_1+X_2+X_3$. The risks $X_1$, $X_2$ and $X_3$ are independent and follow Pareto Type II distributions with tail parameters $\alpha_1=0.7$, $\alpha_2=0.8$ and $\alpha_3=0.9$, respectively. We simulate $R=10^8$ independent realizations of $(X_1,X_2,X_3)$.

Figure \ref{fig:thm_3} highlights two main findings. First, for all three participants, the estimated VaR of the CMRS exceeds that of the initial loss at every probability level $p\in[0.1,0.9]$, consistent with \ref{pen} established in Theorem \ref{th:main}. Second, holding the initial exposures fixed, both the  VaRs of the initial loss and the CMRS decrease as the tail parameter $\alpha_i$ increases. Additionally, the relative gap between the estimated VaRs appears to widen as the tail parameter $\alpha_i$ increases.

\begin{figure}[htbp]
\centering
\includegraphics[width=1\textwidth]{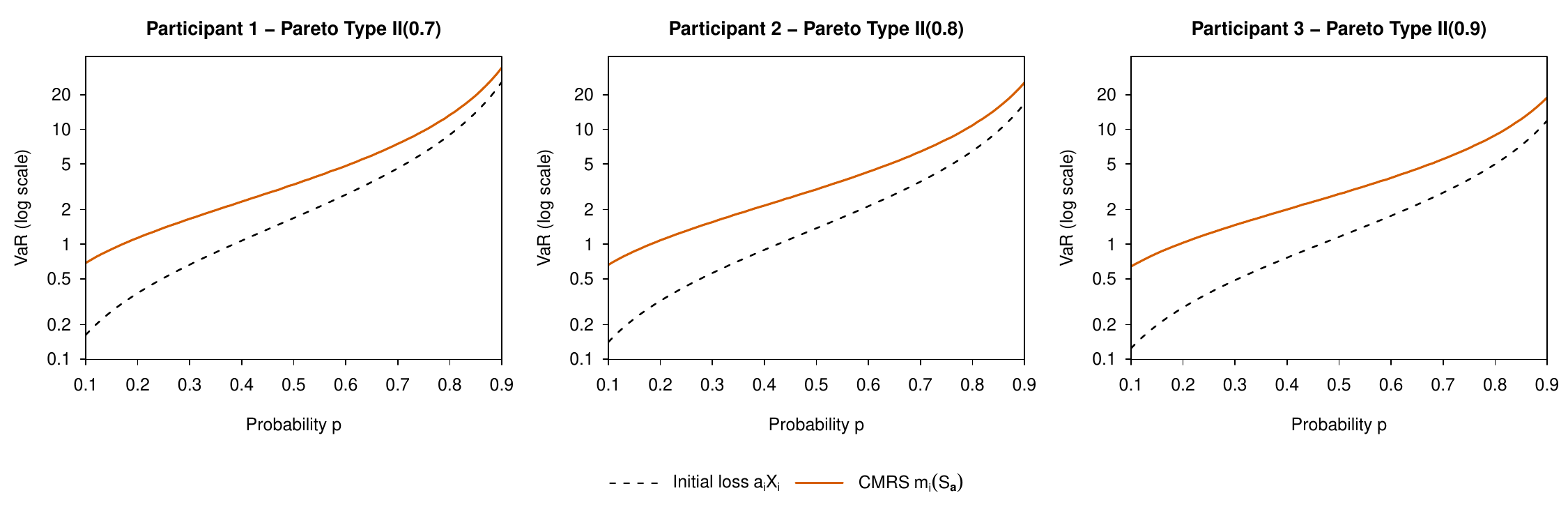}
\captionsetup{font=small}
\caption{Simulated $\mathrm{VaR}_p$ of initial loss $a_iX_i$ and CMRS allocation $m_i(S_{\boldsymbol a})$ for $p\in[0.1,0.9]$ under independent Pareto Type II risks with tail parameter $0.7$ (left), $0.8$ (middle) and $0.9$ (right).}
\label{fig:thm_3}
\end{figure}
\end{example}

For a risk with distribution function $F$ and density $f$, inverted concavity and log-concavity of $F$ are equivalent to the two conditions
\begin{equation}\label{eq:shape}
 x^2f(x)\text{ is increasing},\qquad
 \frac{f(x)}{F(x)}\text{ is decreasing where }F(x)>0 ,
\end{equation}
respectively. Both conditions can be satisfied by the sufficient condition in the next proposition.

\begin{proposition}
\label{prop:ICstar-sufficient}
Let $X$ be a positive risk with distribution function $F$ and differentiable density $f>0$ on $(0,\infty)$. Suppose that $xf'(x)/f(x)$ is decreasing and bounded below by $-2$. Then $X\in\ICstar$.
\end{proposition}
\begin{proof}
Since $xf'(x)/f(x)$ has the same sign as $f'(x)$, its monotonicity implies that $f'$ can change sign only from positive to negative. Moreover, $f'$ must be negative somewhere, since a positive increasing function on $(0,\infty)$ cannot integrate to one. Thus $f$ is unimodal, with mode zero if $f'$ is nonpositive.

The lower bound gives
$$
 \frac{\d}{\d x}\big(x^2f(x)\big)
 =2xf(x)+x^2f'(x)
 =xf(x)\left(2+\frac{xf'(x)}{f(x)}\right)\ge0.
$$
Hence $x^2f(x)$ is increasing. Also,
$$
\frac{F(x)}{xf(x)}
=\frac{1}{xf(x)}\int_0^x f(u)\d u
=\frac{1}{xf(x)}\int_0^1 xf(tx)\d t
=\int_0^1\frac{f(tx)}{f(x)}\d t.
$$
For $0<t<1$, we have
$$
 \frac{\d}{\d x}\log\frac{f(tx)}{f(x)}
 =\frac1x\left(\frac{txf'(tx)}{f(tx)}-\frac{xf'(x)}{f(x)}\right)\ge0.
$$
Thus $f(tx)/f(x)$ is increasing in $x$ for each $0<t<1$. Then $F(x)/(xf(x))$ is increasing. Hence, for $0<x<y$,
$$
 \frac{F(x)}{f(x)}
 =x\frac{F(x)}{xf(x)}
 \le x\frac{F(y)}{yf(y)}
 \le y\frac{F(y)}{yf(y)}
 =\frac{F(y)}{f(y)}.
$$
Taking reciprocals gives $f(x)/F(x)\ge f(y)/F(y)$. Thus both conditions in \eqref{eq:shape} hold, so $F$ is inverted concave and log-concave. Since $f$ is also unimodal, $X\in\ICstar$. 
\end{proof}

Appendix \ref{app:ICstar-examples} uses the  proposition to verify the examples of $\ICstar$ distributions  in Table \ref{tab:ICstar-examples}.

\begin{center}
\begin{savenotes}
\begin{minipage}{0.87\linewidth}
\centering
\captionof{table}{Examples of $\ICstar$ and IC distributions.}
\label{tab:ICstar-examples}
\medskip
\renewcommand{\arraystretch}{1}
\setlength{\tabcolsep}{3.5pt}
\begin{tabular}{c|c|c}
\hline
 & Distribution functions & Parameters\\
\hline
Pareto Type II distribution & $F(x)=1-(x+1)^{-\alpha},\quad x\in\R_{++}$ & $\alpha\le1$\\
\hline
Fr\'echet distribution & $F(x)=\exp(-x^{-\alpha}),\quad x\in\R_{++}$ & $\alpha\le1$\\
\hline
Inverse Burr distribution & $F(x)=(x^\tau/(x^\tau+1))^\alpha,\quad x\in\R_{++}$ & $\tau\le1$\\
\hline
Log-logistic distribution & $F(x)=x^a/(1+x^a),\quad x\in\R_{++}$ & $a\le1$\\
\hline
Beta prime distribution\footnote{For $p,q>0$ and $0\le y\le1$, the regularized incomplete beta function is defined by $I_y(p,q)={\big(\int_0^y t^{p-1}(1-t)^{q-1}\d t\big)/\big(\int_0^1 t^{p-1}(1-t)^{q-1}\d t\big)}$.}
 & $F(x)=I_{x/(1+x)}(p,q),\quad x\in\R_{++}$ & $q\le1$\\
\hline
Burr Type XII distribution & $F(x)=1-(1+x^a)^{-q},\quad x\in\R_{++}$ & $aq\le1$\\
\hline
GB2 distribution & $F(x)=I_{x^a/(1+x^a)}(p,q),\quad x\in\R_{++}$ & $aq\le1$\\
\hline
Absolute Student distribution & $F(x)=I_{x^2/(\nu+x^2)}(1/2,\nu/2),\quad x\in\R_{++}$ & $\nu\le1$\\
\hline
Inverse gamma distribution\footnote{For $\alpha>0$ and $y\ge0$, the upper incomplete gamma function is defined by $\Gamma(\alpha,y)=\int_y^\infty t^{\alpha-1}e^{-t}\d t$, \mbox{with $\Gamma(\alpha)=\Gamma(\alpha,0)$}.}
 & $F(x)=\Gamma(\alpha,1/x)/\Gamma(\alpha),\quad x\in\R_{++}$ & $\alpha\le1$\\
\hline
\end{tabular}
\end{minipage}
\end{savenotes}
\end{center}

\begin{proposition}
\label{prop:mixtures}
Let $\Theta$ be a random parameter taking values in $\mathcal T$. For each $\theta\in\mathcal T$, let $X_\theta\in\IC$ have distribution function $F(\cdot;\theta)$ and density $f(\cdot;\theta)$. Suppose that $F_X(x)=\E[F(x;\Theta)]$ for all $x>0$.
If $f(\cdot;\theta)$ is decreasing on $(0,\infty)$ for all $\theta\in\mathcal T$, then $f_X$ is decreasing on $(0,\infty)$ and $X\in\ICstar$.
\end{proposition}
\begin{proof}
The function
$$
 t\mapsto\bar F_X(1/t)=\E[1-F(1/t;\Theta)]
$$
is concave as an average of concave functions. The mixture density $f_X(x)=\E[f(x;\Theta)]$ is decreasing, hence unimodal. It follows that $F_X$ is concave and therefore log-concave.
\end{proof}

Positive scaling preserves inverted concavity and monotonicity of the density. Thus, if $X\in\IC$ has a decreasing density and $C$ is a positive random variable independent of $X$, Proposition \ref{prop:mixtures} gives $CX\in\ICstar$.
For example, the Pareto distributions in Table \ref{tab:ICstar-examples} have decreasing densities on $(0,\infty)$ and a mixture of them is in $\ICstar$.

We establish some further properties of $\ICstar$ risks that will be useful to prove Theorem \ref{th:main}.
\begin{lemma}\label{lem:icstar-shift}
Suppose that $X\in\ICstar$ and $a>0$. Then $aX\in\ICstar$ and $aX-\operatorname{ess\ inf}(aX)\in\ICstar$.
\end{lemma}
\begin{proof}
Positive scaling preserves log-concavity of the distribution function and unimodality of the density. Since $x^2f_{aX}(x)=a(x/a)^2f_X(x/a)$ is increasing by \eqref{eq:shape}, $aX\in\ICstar$.
Let $\ell=\operatorname{ess\ inf}(aX)$. Since $aX$ has a density, $aX-\ell>0$ almost surely. For $x>0$,
$$
 x^2f_{aX-\ell}(x)=\left(\frac{x}{x+\ell}\right)^2(x+\ell)^2f_{aX}(x+\ell).
$$
The first factor is increasing since $\ell\ge0$, and the second is increasing by \eqref{eq:shape}. Log-concavity of the distribution function and unimodality of the density persist under translation. Thus $aX-\ell\in\ICstar$.
\end{proof}

\begin{lemma}\label{lem:positive-density}
Let $k\ge1$. Suppose that $Y_1,\dots,Y_k\in\IC$ are independent and positive, and have log-concave distribution functions, with $\operatorname{ess\ inf}Y_j=0$ for all $j\in[k]$. Then each $Y_j$ has a positive continuous density on $(0,\infty)$, and so does $\sum_{j=1}^k Y_j$.
\end{lemma}
\begin{proof}
Fix $j\in[k]$ and write $F=F_{Y_j}$ and $f=f_{Y_j}$. Since $\operatorname{ess\ inf}Y_j=0$, $F(x)>0$ for every $x>0$. If $f(x)=0$ for some $x>0$, monotonicity of $t^2f(t)$ would imply $f(t)=0$ for all $0<t<x$, contradicting $F(x)>0$.

Since $t^2f(t)$ is increasing, it has finite one-sided
limits at every $x>0$, and
$$
\lim_{t\uparrow x}t^2f(t)
\le x^2f(x)
\le\lim_{t\downarrow x}t^2f(t).
$$
Dividing by $x^2$ gives $f(x-)\le f(x)\le f(x+)$. By concavity of $\log F$,
$$
 \frac{f(x-)}{F(x)}
 =\lim_{h\downarrow0}\frac{\log F(x)-\log F(x-h)}{h}
 \ge\lim_{h\downarrow0}\frac{\log F(x+h)-\log F(x)}{h}
 =\frac{f(x+)}{F(x)}.
$$
Thus $f(x-)=f(x)=f(x+)$, so $f$ is continuous on $(0,\infty)$. The positivity and continuity of the density of 
$\sum_{j=1}^k Y_j$ on $(0,\infty)$ follow by convolution.
\end{proof}

\section{Proof of Theorem \ref{th:main}}\label{sec:main-proof}

Fix $\boldsymbol a=(a_1,\dots,a_n)\in\R_{++}^n$ and $i\in[n]$.  
By Lemma \ref{lem:quantile}, $a_iX_i\lst m_i(S_{\boldsymbol a})$ follows if
$$
 m_i(s)\ge Q_{a_iX_i}(F_{S_{\boldsymbol a}}(s))
 \qquad\text{for }F_{S_{\boldsymbol a}}\text{-almost every }s.
$$
Due to translation invariance of the above relation,
we may assume without loss of generality that $\operatorname{ess\ inf}(a_jX_j)=0$ for all $j\in[n]$ by Lemma \ref{lem:icstar-shift}.
Fix $s$ with $u=F_{S_{\boldsymbol a}}(s)\in(0,1)$ for which $\int_0^s k(x)f_Y(s-x)\d x$ is positive. Write $Y=S_{\boldsymbol a}-a_iX_i$. By Lemma \ref{lem:positive-density}, $a_iX_i$ has a positive continuous density on $(0,\infty)$. Let
$$
 z=Q_{a_iX_i}(u)\qquad\text{and} \qquad k(x)=\frac{f_{a_iX_i}(x)}{f_{a_iX_i}(z)}.
$$
Then $0<z<s$, $k(z)=1$ and $x^2k(x)$ is increasing by inverted concavity. Following \cite{BW}, we have
$$
 m_i(s)-z
 =\frac{\int_0^s (x-z)k(x)f_Y(s-x)\d x}
 {\int_0^s k(x)f_Y(s-x)\d x}.
$$
Hence, it suffices to show that the numerator is nonnegative, or equivalently, that
\begin{equation}\label{eq:goal}
 \underbrace{\int_0^z (z-x)f_Y(s-x)k(x)\d x}_{A_-}
 \le\underbrace{\int_z^s (x-z)f_Y(s-x)k(x)\d x}_{A_+}.
\end{equation}
For this, a useful identity is given below.
By independence of $X_1,\dots,X_n$ and that positive IC risks have densities,
$$
 \int_0^z f_{a_iX_i}(x)\d x
 =F_{a_iX_i}(z)=u=F_{S_{\boldsymbol a}}(s)
 =\int_0^s f_{a_iX_i}(x)F_Y(s-x)\d x.
$$
Splitting the last integral at $z$ and dividing by $f_{a_iX_i}(z)$ gives
\begin{equation}\label{eq:id}
 \underbrace{\int_0^z \bar F_Y(s-x)k(x)\d x}_{B_-}
 =\underbrace{\int_z^s F_Y(s-x)k(x)\d x}_{B_+}.
\end{equation}
To deduce $A_-\le A_+$ from $B_-=B_+$, we first present two technical lemmas. For $0\le a<z$, define
\begin{equation}\label{eq:cutoff-integrals}
 B_a=\int_a^z\bar F_Y(s-x)\d x,\qquad
 A_a=\int_a^z(z-x)f_Y(s-x)\d x,\qquad
 \lambda_a=\frac{z-a}{\E[s-a-Y\mid Y<s-a]}.
\end{equation}

\noindent\begin{minipage}{\linewidth}
\begin{lemma}\label{lem:comparisons}
For $0\le a<z$, the following statements hold.
\begin{enumerate}[(i)]
\item $A_a/B_a\le A_+/B_+$.
\item If $\lambda_a<1$ and $k(x)\le1$ for $x\ge z$, then $A_+-A_a\ge\lambda_a(B_+-B_a)$.
\end{enumerate}
\end{lemma}
\end{minipage}

\begin{lemma}\label{lem:pool}
Let $k\ge1$ and $Y=\sum_{j=1}^k Y_j$, where $Y_1,\dots,Y_k\in\IC$ are independent and positive, and have log-concave distribution functions. Then for every $s>0$, the following inequalities hold.
\begin{enumerate}[(i)]
\item $F_Y(s)\sqrt{\E[(s-Y)_+^2]}\le\E[(s-Y)_+]$.
\item $f_Y(s)\E[(s-Y)_+]\le F_Y(s)\bar F_Y(s)$.
\end{enumerate}
\end{lemma}
We prove Lemma \ref{lem:comparisons} in Appendix \ref{sec:comp}, and Lemma \ref{lem:pool} in Appendix \ref{sec:pool}.

We prove \eqref{eq:goal}. For $0<v<1$, continuity and unimodality of $k$ and $k(z)=1$ give
\[
 \{x\in(0,z):k(x)>v\}=(a(v),z)
 \qquad\text{for some }0\le a(v)<z.
\]
Hence $a(v)$ is increasing and, for $0<x<z$,
\[
 k(x)=\int_0^1\one_{\{a(v)<x\}}\d v+(k(x)-1)_+.
\]
Define
\[
 A_{\rm ex}=\int_0^z(z-x)f_Y(s-x)(k(x)-1)_+\d x \qquad \text{and} \qquad
 B_{\rm ex}=\int_0^z\bar F_Y(s-x)(k(x)-1)_+\d x.
\]
By Tonelli's theorem and \eqref{eq:id},
\begin{equation}\label{eq:split-layer}
\begin{aligned}
 A_-&=\int_0^1\int_{a(v)}^z(z-x)f_Y(s-x)\d x\d v+A_{\rm ex}
     =\int_0^1 A_{a(v)}\d v+A_{\rm ex},\\
 B_+=B_-&=\int_0^1\int_{a(v)}^z\bar F_Y(s-x)\d x\d v+B_{\rm ex}
     =\int_0^1 B_{a(v)}\d v+B_{\rm ex}.
\end{aligned}
\end{equation}

By Lemma \ref{lem:comparisons}(i), $A_+-A_a\ge(A_+/B_+)(B_+-B_a)$. Taking $a=a(v)$ and integrating over $v$ gives
\[
 A_+-A_-+A_{\rm ex}
 =\int_0^1(A_+-A_{a(v)})\d v
 \ge\frac{A_+}{B_+}\int_0^1(B_+-B_{a(v)})\d v
 =\frac{A_+}{B_+}B_{\rm ex}.
\]
Thus $A_-\le A_+$ if $A_{\rm ex}\le (A_+/B_+)B_{\rm ex}$.

It remains to consider $A_{\rm ex}>(A_+/B_+)B_{\rm ex}\ge0$. Then $k(x_0)>1$ for some $x_0\in(0,z)$, since otherwise  $A_{\rm ex}=0$. By continuity, $k>1$ on an interval containing $x_0$. Hence $B_{\rm ex}>0$ since $\bar F_Y(s-x)>0$ for $0<x<z$. Since $k(x_0)>k(z)=1$ and $x_0<z$, unimodality implies that the mode of $k$ lies strictly to the left of $z$. Hence $k(x)\le1$ for all $x\ge z$.

By \eqref{eq:split-layer}, $A_-\le A_+$ is equivalent to
\[
 \int_0^1(A_+-A_{a(v)})\d v\ge A_{\rm ex}.
\]
Since $B_{\rm ex}>0$, the second line of \eqref{eq:split-layer} gives
\[
 A_{\rm ex}
 =\frac{A_{\rm ex}}{B_{\rm ex}}B_{\rm ex}
 =\frac{A_{\rm ex}}{B_{\rm ex}}\int_0^1(B_+-B_{a(v)})\d v
 =\int_0^1\frac{A_{\rm ex}}{B_{\rm ex}}(B_+-B_{a(v)})\d v.
\]
Thus it remains to show that
\[
 \int_0^1(A_+-A_{a(v)})\d v
 \ge\int_0^1\frac{A_{\rm ex}}{B_{\rm ex}}(B_+-B_{a(v)})\d v.
\]
 For $0<v<1$ and $a=a(v)$, it suffices to show that
\begin{equation}
 A_+-A_a\ge\frac{A_{\rm ex}}{B_{\rm ex}}(B_+-B_a).
\end{equation}
\begin{enumerate}[\itshape{Case} 1.]
\item \textit{$B_a\ge B_+$.} Since $A_{\rm ex}/B_{\rm ex}>A_+/B_+$ and $B_+-B_a\le0$, Lemma \ref{lem:comparisons}(i) gives
\[
 A_+-A_a\ge\frac{A_+}{B_+}(B_+-B_a)
 \ge\frac{A_{\rm ex}}{B_{\rm ex}}(B_+-B_a).
\]
\item \textit{$B_a<B_+$.} To apply Lemma \ref{lem:comparisons}(ii), we show $A_{\rm ex}/B_{\rm ex}\le\lambda_a<1$. Since $k(x)\le1$  for $x\ge z$,
\begin{align*}
 z-a&=\int_a^z\big(\bar F_Y(s-x)+F_Y(s-x)\big)\d x\\*
 &=B_a+\int_a^z F_Y(s-x)\d x
 <B_++\int_a^z F_Y(s-x)\d x\\*
 &\le\int_a^s F_Y(s-x)\d x
 =F_Y(s-a)\E[s-a-Y\mid Y<s-a].
\end{align*}
Thus $\lambda_a<1$. Whenever $0<x<z$ and $k(x)>1$, we have $a<x$ since $k(x)>v$. As $\E[Y\mid Y<t]$ is increasing in $t$,
\begin{align*}
 \E[s-x-Y\mid Y<s-x]
 &\ge\E[s-a-Y\mid Y<s-a]-(x-a)\\*
 &=\frac{z-a}{\lambda_a}-(x-a)\ge\frac{z-x}{\lambda_a}.
\end{align*}
By Lemma \ref{lem:pool}(ii) at $s-x$,
\[
 (z-x)f_Y(s-x)
 \le\lambda_a f_Y(s-x)\E[s-x-Y\mid Y<s-x]
 \le\lambda_a\bar F_Y(s-x).
\]
Multiplying by $(k(x)-1)_+$ and integrating over $(0,z)$ gives $A_{\rm ex}\le\lambda_a B_{\rm ex}$. Hence Lemma \ref{lem:comparisons}(ii) yields
\[
 A_+-A_a\ge\lambda_a(B_+-B_a)
 \ge\frac{A_{\rm ex}}{B_{\rm ex}}(B_+-B_a).
\]
\end{enumerate}
The proof is complete.

\section{Conclusion}
\label{sec: conclusion}
In this paper, we establish conditions under which CMRS increases each participant's risk in usual stochastic order for independent infinite-mean losses with arbitrary initial exposures. For two independent participants, Theorem \ref{thm:CP_2} establishes that inverted concavity suffices for \ref{pen}. However, Example \ref{ex:ic-failure} shows that this condition is insufficient for larger pools, even for iid risks. By imposing additional log-concavity and unimodality conditions, Theorem \ref{th:main} establishes \ref{pen} for independent but not necessarily identically distributed risks in $\ICstar$ for pools of arbitrary size. 

For iid inverted concave risks with arbitrary positive exposures, Theorem \ref{th:exposure-ranking} further shows that the participant with the largest exposure bears the smallest allocation per unit of exposure almost surely. Thus, it suffices to verify \ref{pen} for this participant. Our results demonstrate that the  benefit of CMRS can be reversed under infinite-mean models. Under the relevant assumptions, retaining the initial loss is preferred to pooling under every law-invariant monotone risk measure well defined for the losses considered.

\section*{Declaration of competing interests}
The authors declare that they have no known competing financial interests or personal relationships that could have appeared to influence the work reported in this paper.

\section*{Declaration of generative AI use}
Extensive discussions with ChatGPT (OpenAI) help to obtain the proofs. ChatGPT (OpenAI) is also used to assist with writing.

\appendix
\makeatletter
\let\cmrs@seccntformat\@seccntformat
\renewcommand{\@seccntformat}[1]{\appendixname\space\csname the#1\endcsname.\quad}
\section{Proof of Example \ref{ex:ic-failure}}
\label{app:ic-failure}

\begin{proof}
To prove \eqref{eq:ic-reversal}, it suffices to show that $m_1(s)<100$ for $F_{S_{\boldsymbol a}}$-almost every $s$ such that $F_{S_{\boldsymbol a}}(s)\le p$. Indeed, this would give
$
 \{F_{S_{\boldsymbol a}}(S_{\boldsymbol a})\le p\}
 \subseteq \{m_1(S_{\boldsymbol a})<100\}.
$
Since $S_{\boldsymbol a}$ has a continuous distribution, $F_{S_{\boldsymbol a}}(S_{\boldsymbol a})$ is uniform on $(0,1)$, so
\begin{align*}
 \p(m_1(S_{\boldsymbol a})<100)\ge\p(F_{S_{\boldsymbol a}}(S_{\boldsymbol a})\le p)=p>p(1-\epsilon)=\p(100X_1<100).
\end{align*}
Since $m_1(s)\le s$ for $F_{S_{\boldsymbol a}}$-almost every $s$, it remains to consider $s\ge100$ such that $F_{S_{\boldsymbol a}}(s)\le p$. We will show $(100-m_1(s))f_{S_{\boldsymbol a}}(s)\ge 0$.

Write $Y=X_2+X_3$. Since $f_{100X_1}$ is decreasing on $(100,\infty)$,  we have
\begin{align*}
 (100-m_1(s))f_{S_{\boldsymbol a}}(s) &=\int_0^s(100-x)f_{100X_1}(x)f_Y(s-x)\d x\\
 &=\int_0^{100}(100-x)f_{100X_1}(x)f_Y(s-x)\d x-\int_{100}^s(x-100)f_{100X_1}(x)f_Y(s-x)\d x\\
 &\ge\int_0^{100}(100-x)f_{100X_1}(x)f_Y(s-x)\d x-\int_{100}^s\int_{100}^x f_{100X_1}(t)f_Y(s-x)\d t\d x\\
 &=\int_0^{100}(100-x)f_{100X_1}(x)f_Y(s-x)\d x-\int_{100}^s f_{100X_1}(t)\int_t^s f_Y(s-x)\d x\d t\\
 &\ge\int_0^{10}(100-x)f_{100X_1}(x)f_Y(s-x)\d x-\int_{100}^s f_{100X_1}(x)F_Y(s-x)\d x\\
 &=\int_0^{10}(100-x)f_{100X_1}(x)f_Y(s-x)\d x+\int_0^{100}f_{100X_1}(x)F_Y(s-x)\d x-F_{S_{\boldsymbol a}}(s)\\
 &\ge\int_0^{10}\big(F_Y(s-x)+(100-x)f_Y(s-x)\big)f_{100X_1}(x)\d x-p,
\end{align*}
where the last inequality uses $F_{S_{\boldsymbol a}}(s)\le p$. Since
$$
 \int_0^{10} f_{100X_1}(x)\d x=\p(100X_1\le10)=p(1-10\epsilon)=p(1-10^{-5}),
$$
the integral in the last line exceeds $p$ if
$$
 F_Y(s-x)+(100-x)f_Y(s-x)>\frac{1}{1-10^{-5}},\qquad 0<x<10.
$$

To verify this bound, we first show that $s<102.5$. Write $X_j=B_jP_j$ for independent copies $(B_j,P_j)$ of $(B,P)$. Let $G,g$ denote the distribution function and density of $P_2+P_3$. By \citet{Ramsay}, $\bar G(r)=2/r+2\log(r-1)/r^2$ for $r>2$. Conditioning on $B_1$ gives
\begin{align*}
 F_{S_{\boldsymbol a}}(102.5) &=p\p(S_{\boldsymbol a}\le102.5\mid B_1=\epsilon)+(1-p)\p(S_{\boldsymbol a}\le102.5\mid B_1=1)\\
 &=p\p(100\epsilon P_1+Y\le102.5)+(1-p)\p(100P_1+Y\le102.5)\\
 &\ge p\p(100\epsilon P_1\le10,P_2+P_3\le90)+(1-p)\p(P_1\le1.001,P_2+P_3\le2.4)\\
 &=p\p(100\epsilon P_1\le10)G(90)+(1-p)\p(P_1\le1.001)G(2.4)\\
 &=p(1-10\epsilon)G(90)+\frac{1-p}{1001}G(2.4)\approx0.00102639616>0.001=p,
\end{align*}
so $F_{S_{\boldsymbol a}}(s)\le p$ implies $s<102.5$.

For $0<x<10$, let $r=s-x$. Then $90<r<102.5$.  Since $Y\le P_2+P_3$, we have $F_Y\ge G$ and $f_Y\ge(1-p)^2g$. We have
\begin{align*}
 F_Y(s-x)+(100-x)f_Y(s-x)&\ge G(r)+(100-x)(1-p)^2g(r)\\
 &\ge G(r)+(100-x-200p)g(r)\\
 &> G(r)+(r-3)g(r).
\end{align*}
It therefore suffices to bound $G(r)+(r-3)g(r)$ from below on this interval. We have
$$
 g(r)=-\bar G'(r)=\frac{2}{r^2}+\frac{4\log(r-1)}{r^3}-\frac{2}{r^2(r-1)}.
$$
Substituting these expressions for $g(r)$ and $\bar G(r)$, we obtain
\begin{align*}
 \frac{r^2}{2}\big((r-3)g(r)-\bar G(r)\big)
 &=\left(1-\frac6r\right)\log(r-1)-3-\frac{r-3}{r-1}\\
 &>\frac{14}{15}\log89-4>0.18.
\end{align*}
Multiplying by $2/r^2$ and using $r<102.5$, we obtain
$$
 (r-3)g(r)-\bar G(r)>\frac{0.36}{r^2}>\frac{0.36}{102.5^2}\approx0.0000342653>\frac{1}{99999}.
$$
Consequently,
$$
 G(r)+(r-3)g(r)>1+\frac{1}{99999}=\frac{1}{1-10^{-5}}.
$$
Thus $(100-m_1(s))f_{S_{\boldsymbol a}}(s)>0$, so $m_1(s)<100$. This proves \eqref{eq:ic-reversal}.
\end{proof}

\section{Verification of the examples in \texorpdfstring{$\ICstar$}{IC*}}\label{app:ICstar-examples}
\let\@seccntformat\cmrs@seccntformat
\makeatother

By Proposition \ref{prop:ICstar-sufficient}, it suffices to show that $xf'(x)/f(x)$ is decreasing and bounded below by $-2$ on $(0,\infty)$ for each density $f$ in Table \ref{tab:ICstar-examples}.

\subsection{The GB2 family}

The Pareto, inverse Burr, log-logistic, beta prime and Burr Type XII distributions are special cases of the generalized beta distribution of the second kind (GB2) \citep[Chapter 6]{KK03}. For $a,p,q>0$, the GB2 density is
$$
 f(x)=\frac{a}{B(p,q)}\frac{x^{ap-1}}{(1+x^a)^{p+q}},\qquad x>0,
$$
where $B(p,q)=\int_0^1 t^{p-1}(1-t)^{q-1}\d t$.
Differentiating $f$ gives
\begin{align*}
 f'(x)
 &=\frac{a}{B(p,q)}\left(
 \frac{(ap-1)x^{ap-2}}{(1+x^a)^{p+q}}
 -\frac{a(p+q)x^{ap+a-2}}{(1+x^a)^{p+q+1}}\right)\\
 &=f(x)\left(\frac{ap-1}{x}-\frac{a(p+q)x^{a-1}}{1+x^a}\right).
\end{align*}
Hence
$$
 \frac{xf'(x)}{f(x)}=ap-1-a(p+q)\frac{x^a}{1+x^a}
 =-1-aq+\frac{a(p+q)}{1+x^a}.
$$
This decreases from $ap-1$ to $-1-aq$. If $aq\le1$, then $xf'(x)/f(x)>-1-aq\ge-2$. The parameter triples $(a,p,q)$ for the five special cases listed above are $(1,1,\alpha)$, $(\tau,\alpha,1)$, $(a,1,1)$, $(1,p,q)$ and $(a,1,q)$, respectively. 

\subsection{Absolute Student distribution}

The absolute Student density with $\nu$ degrees of freedom is proportional to $(1+x^2/\nu)^{-(1+\nu)/2}$ so
$$
 \frac{xf'(x)}{f(x)}=-(1+\nu)\frac{x^2}{\nu+x^2}
 =-1-\nu+\frac{\nu(1+\nu)}{\nu+x^2}.
$$
This decreases from zero to $-1-\nu$. If $\nu\le1$, then $xf'(x)/f(x)>-1-\nu\ge-2$.

\subsection{Inverse gamma distribution}

The inverse gamma density at unit scale is proportional to $x^{-1-\alpha}\exp(-1/x)$, so
$$
 \frac{xf'(x)}{f(x)}=-1-\alpha+\frac1x.
$$
It decreases to $-1-\alpha$. If $\alpha\le1$, then $xf'(x)/f(x)>-1-\alpha\ge-2$.

\subsection{Fr\'echet distribution}

The Fr\'echet density $f(x)=\alpha x^{-1-\alpha}\exp(-x^{-\alpha})$ satisfies
$$
 \frac{xf'(x)}{f(x)}=-1-\alpha+\alpha x^{-\alpha}.
$$
This decreases to $-1-\alpha$. If $0<\alpha\le1$, then $xf'(x)/f(x)>-1-\alpha\ge-2$.

\makeatletter
\renewcommand{\@seccntformat}[1]{\appendixname\space\csname the#1\endcsname.\quad}
\section{Proofs of Lemmas \ref{lem:comparisons} and \ref{lem:pool}}
\label{app:lemma_4_5}
\let\@seccntformat\cmrs@seccntformat
\makeatother

Let $Y$ be as in Lemma \ref{lem:pool}. That is, $Y=\sum_{j=1}^k Y_j$, where $k\ge1$ and $Y_1,\dots,Y_k\in\IC$ are independent and positive, and have log-concave distribution functions. For the next two lemmas, suppose in addition that $\operatorname{ess\ inf}Y_j=0$ for all $j\in[k]$. Write $F=F_Y$, $f=f_Y$ and, for $v\in\R$, let
\[
 U(v)=\E[(v-Y)_+]=\int_0^v F(x)\d x,\qquad
 V(v)=\E[(v-Y)_+^2]=2\int_0^v U(x)\d x.
\]
For $r>0$, let $q=F(r)\in(0,1)$ and $\mu=U(r)/q=\E[r-Y\mid Y<r]\in(0,r)$.

\begin{lemma}\label{lem:conditional-inequalities}
Suppose that both inequalities in Lemma \ref{lem:pool} hold for $Y$. Then the following statements hold for every $r>0$.
\begin{enumerate}[(i)]
\item $\int_0^r(t-\mu)^2 f(r-t)\d t\le(1-q)\mu^2$.
\item For $0<v\le r$, $\sqrt{V(v)}-U(v)\le(1-q)\mu$ and $U(v)\bar F(v)\le q\mu(1-q)$.
\item For $0<t<\mu$, $q(\mu-t)^2 f(r-t)\le\mu(1-q)F(r-t)$.
\end{enumerate}
\end{lemma}
\begin{proof}
Fix $r>0$. By assumption, the two inequalities in Lemma \ref{lem:pool} hold and  are rewritten as
\[
 F(v)\sqrt{V(v)}\le U(v)
 \qquad\text{and}\qquad
 U(v)f(v)\le F(v)\bar F(v),\qquad v>0.
\]

\noindent\textit{(i)} Changing variables to $x=r-t$ and using $U(r)=q\mu$ and $F(r)=q$, we obtain
\begin{align*}
 \int_0^r(t-\mu)^2 f(r-t)\d t
 &=\int_0^r(r-x-\mu)^2 f(x)\d x\\
 &=\int_0^r(r-x)^2 f(x)\d x
   -2\mu\int_0^r(r-x) f(x)\d x+\mu^2 F(r)\\
 &=V(r)-2\mu U(r)+q\mu^2=V(r)-q\mu^2.
\end{align*}
It therefore suffices to show that $V(r)\le\mu^2$. Indeed, by Lemma \ref{lem:pool}(i),
\(
F(r)\sqrt{V(r)}\le U(r)=q\mu,
\)
which gives the desired result.

\noindent\textit{(ii)}  We have  $U'(v)=F(v)$ and $V'(v)=2U(v)$. Since $F(v)>0$ for $v>0$, we have $V(v)>0$ on $(0,\infty)$. Thus
\begin{align*}
 \frac{\d}{\d v}\big(\sqrt{V(v)}-U(v)\big)
 &=\frac{V'(v)}{2\sqrt{V(v)}}-U'(v)
 =\frac{U(v)-F(v)\sqrt{V(v)}}{\sqrt{V(v)}}\ge0,\\
 \frac{\d}{\d v}\big(U(v)\bar F(v)\big)
 &=U'(v)\bar F(v)-U(v)f(v)
 =F(v)\bar F(v)-U(v)f(v)\ge0,
\end{align*}
where the two inequalities follow from Lemma \ref{lem:pool}(i) and (ii), respectively. Consequently, for $0<v\le r$, using $\sqrt{V(r)}\le\mu$ from part (i), we have
\begin{align*}
 \sqrt{V(v)}-U(v)&\le\sqrt{V(r)}-U(r)\le\mu-q\mu=(1-q)\mu,\\
 U(v)\bar F(v)&\le U(r)\bar F(r)=q\mu(1-q).
\end{align*}

\noindent\textit{(iii)} Fix $0<t<\mu$. Since $F$ is increasing,
\begin{align*}
 U(r-t)&=U(r)-\int_{r-t}^r F(x)\d x\ge U(r)-tF(r)=q\mu-tq=q(\mu-t)>0.
\end{align*}
Then
\begin{align*}
 q^2(\mu-t)^2 f(r-t)
 \le U(r-t)^2 f(r-t)\le U(r-t)\bar F(r-t)F(r-t)\le q\mu(1-q)F(r-t),
\end{align*}
where the second inequality follows from Lemma \ref{lem:pool}(ii) and the last from part (ii). This completes the proof.
\end{proof}

\begin{lemma}\label{lem:conditional-monotonicity}
The function $f/F$ is decreasing on $(0,\infty)$, while $U/F$ and $V/U$ are increasing on $(0,\infty)$.
\end{lemma}
\begin{proof}
For each $j\in[k]$, log-concavity of $F_{Y_j}$ implies that
\[
 \frac{\d}{\d v}\log F_{Y_j}(v)=\frac{f_{Y_j}(v)}{F_{Y_j}(v)}
\]
is decreasing on $(0,\infty)$. By \citet[Corollary 3.3]{BMP}, this property is preserved under convolution. Since $Y_1,\dots,Y_k$ are independent, it follows by induction on $k$ that $f/F$ is decreasing. By Lemma \ref{lem:positive-density}, $f$ is positive on $(0,\infty)$, so $F/f$ is increasing.

For $v>0$ we have
\begin{align*}
 \frac{U(v)}{F(v)}
=\frac{1}{F(v)}\int_0^v\frac{F(x)}{f(x)}f(x)\d x\le\frac{1}{F(v)}\frac{F(v)}{f(v)}\int_0^v f(x)\d x
 =\frac{F(v)}{f(v)}.
\end{align*}
Hence, using $U'=F$ and $F'=f$,
\[
 \frac{\d}{\d v}\left(\frac{U(v)}{F(v)}\right)
 =\frac{F(v)^2-U(v)f(v)}{F(v)^2}
 =\frac{f(v)}{F(v)}
 \left(\frac{F(v)}{f(v)}-\frac{U(v)}{F(v)}\right)\ge0.
\]
Since $V(v)=2\int_0^v U(x)\d x$ and $U(v)=\int_0^v F(x)\d x$,
\begin{align*}
 \frac{V(v)}{2U(v)}
=\frac{1}{U(v)}\int_0^v\frac{U(x)}{F(x)}F(x)\d x\le\frac{1}{U(v)}\frac{U(v)}{F(v)}\int_0^v F(x)\d x
 =\frac{U(v)}{F(v)}.
\end{align*}
Therefore, using $V'=2U$ and $U'=F$,
\[
 \frac{\d}{\d v}\left(\frac{V(v)}{U(v)}\right)
 =\frac{2U(v)^2-V(v)F(v)}{U(v)^2}
 =\frac{2F(v)}{U(v)}
 \left(\frac{U(v)}{F(v)}-\frac{V(v)}{2U(v)}\right)\ge0.
\]
The proof is complete.
\end{proof}

\subsection{Proof of Lemma \ref{lem:comparisons}}\label{sec:comp}
\begin{proof}
Fix $0\le a<z$ and let $r=s-a$, $d=z-a$ and $\lambda=\lambda_a=d/\mu$.  Recall from \eqref{eq:goal}--\eqref{eq:cutoff-integrals} that
\begin{align*}
 A_a&=\int_a^z(z-x)f(s-x)\d x,&
 A_+&=\int_z^s(x-z)f(s-x)k(x)\d x,\\
 B_a&=\int_a^z\bar F(s-x)\d x,&
 B_+&=\int_z^s F(s-x)k(x)\d x.
\end{align*}
Changing variables to $t=x-a$ gives
\begin{equation}\label{eq:shifted-integrals}
\begin{aligned}
 A_a&=dq-U(r)+U(r-d),&
 A_+&=\int_d^r(t-d)f(r-t)k(a+t)\d t,\\
 B_a&=A_a+(1-q)d,&
 B_+&=\int_d^r F(r-t)k(a+t)\d t,
\end{aligned}
\end{equation}
where  $A_a$ is obtained by integration by parts as follows.
\begin{align*}
 A_a&=\int_0^d(d-t)f(r-t)\d t=-\left[(d-t)F(r-t)\right]_0^d-\int_0^d F(r-t)\d t=dq-U(r)+U(r-d).
\end{align*}

\paragraph{Part (i).}
By \eqref{eq:shifted-integrals}, we have
\[
 \frac{A_+}{B_+}
 =\frac{\int_d^r(t-d)f(r-t)k(a+t)\d t}
 {\int_d^r F(r-t)k(a+t)\d t}
 =\frac{\displaystyle\int_d^r g(t)h(t)\frac{F(r-t)}{t^2}\d t}
 {\displaystyle\int_d^r h(t)\frac{F(r-t)}{t^2}\d t},
\]
where
\[
 g(t)=\frac{(t-d)f(r-t)}{F(r-t)}
 \qquad\text{and}\qquad
 h(t)=t^2k(a+t),\qquad d<t<r.
\]
Let $T$ have density proportional to $F(r-t)/t^2$ on $(d,r)$. We have
\[
 \frac{A_+}{B_+}=\frac{\E[g(T)h(T)]}{\E[h(T)]}.
\]
By Lemma \ref{lem:conditional-monotonicity}, $f/F$ is decreasing, so $f(r-t)/F(r-t)$ is increasing in $t$. Since $t-d$ is nonnegative and increasing on $(d,r)$, $g$ is increasing. By inverted concavity, $x^2k(x)$ is increasing. Hence
\[
 h(t)=\left(\frac{t}{a+t}\right)^2(a+t)^2k(a+t)
\]
is also increasing, being the product of two nonnegative increasing functions.

Let $T'$ be an independent copy of $T$. Since $g$ and $h$ are increasing, $(g(T)-g(T'))(h(T)-h(T'))\ge0$. Taking expectations and using the independence of $T$ and $T'$, we obtain
\begin{align*}
 0\le\E[(g(T)-g(T'))(h(T)-h(T'))]=2\E[g(T)h(T)]-2\E[g(T)]\E[h(T)]
 =2\cov(g(T),h(T)).
\end{align*}
Let $w(t)=(t-d)f(r-t)$. Changing the order of integration gives
\begin{align*}
 \int_d^r F(r-t)t^{-2}\d t
 &=\int_d^r t^{-2}\left(\int_t^r f(r-x)\d x\right)\d t\\
 &=\int_d^r f(r-x)\left(\int_d^x t^{-2}\d t\right)\d x\\
 &=\int_d^r f(r-x)\left(\frac{1}{d}-\frac{1}{x}\right)\d x\\
 &=\frac{1}{d}\int_d^r (x-d)f(r-x)x^{-1}\d x=\frac{1}{d}\int_d^r w(t)t^{-1}\d t.
\end{align*}
Consequently, we obtain
\begin{align*}
 \frac{A_+}{B_+}
 &=\frac{\E[g(T)h(T)]}{\E[h(T)]}
 \ge\E[g(T)]
 =\frac{\int_d^r w(t)t^{-2}\d t}{\int_d^r F(r-t)t^{-2}\d t}=d\frac{\int_d^r w(t)t^{-2}\d t}{\int_d^r w(t)t^{-1}\d t}.
\end{align*}
Let $Z$ have density proportional to $w$ on $(d,r)$. Since $t$ is increasing and $t^{-2}$ is decreasing on $(d,r)$, the same covariance argument gives
\(
 0\ge\cov(Z,Z^{-2})=\E[Z^{-1}]-\E[Z]\E[Z^{-2}].
\)
Hence
\begin{align*}
 d\frac{\int_d^r w(t)t^{-2}\d t}{\int_d^r w(t)t^{-1}\d t}
=d\frac{\E[Z^{-2}]}{\E[Z^{-1}]}\ge\frac{d}{\E[Z]}
 =d\frac{\int_d^r w(t)\d t}{\int_d^r t w(t)\d t}=\frac{d}{d+V(r-d)/U(r-d)}.
\end{align*}
Thus 
$$\frac{A_+}{B_+}\ge \frac{d}{d+V(r-d)/U(r-d)}.$$
It therefore suffices to show
\[
 \frac{A_a}{B_a}\le\frac{d}{d+V(r-d)/U(r-d)}.
\]
Since $B_a=A_a+(1-q)d$ by \eqref{eq:shifted-integrals}, we need to show
\[
 A_a\frac{V(r-d)}{U(r-d)}\le(1-q)d^2.
\]
Let $c=(1-q)\mu$. For $r-d\le v\le r$, $\sqrt{V(v)}-U(v)\le c$ by Lemma \ref{lem:conditional-inequalities}(ii). Since $U$ is increasing and $V/U$ is increasing by Lemma \ref{lem:conditional-monotonicity}, we obtain from the expression for $A_a$ in \eqref{eq:shifted-integrals}
\begin{align*}
 A_a\frac{V(r-d)}{U(r-d)}
 &=(dq-U(r)+U(r-d))\frac{V(r-d)}{U(r-d)}\\
 &\le(dq-U(r)+U(v))\frac{V(v)}{U(v)}\le(dq-U(r)+U(v))\frac{(U(v)+c)^2}{U(v)}.
\end{align*}
This bound holds for every $v\in[r-d,r]$. To make the right-hand side equal to $(1-q)d^2$, it suffices to find $v\in[r-d,r]$ such that
\[
 d=(U(r)-U(v))\left(1+\frac{c}{U(v)}\right).
\]

To see that such a $v$ exists, consider the function
\[
 v\mapsto (U(r)-U(v))\left(1+\frac{c}{U(v)}\right).
\]
Since $r-d=s-z>0$, $U$ is continuous and positive on $[r-d,r]$. Hence this function is continuous on $[r-d,r]$ and takes the value zero at $v=r$. It therefore suffices to show that its value at $v=r-d$ is at least $d$.

For $0<x\le r$, $U(x)/F(x)\le\mu$ by Lemma \ref{lem:conditional-monotonicity} and $U(x)\bar F(x)\le q\mu(1-q)$ by Lemma \ref{lem:conditional-inequalities}(ii). Then
\[
 \frac{U(x)^2\bar F(x)}{F(x)}
 \le \mu\cdot q\mu(1-q)
 =\underbrace{(1-q)\mu}_{c}\underbrace{q\mu}_{U(r)}
 =cU(r),
\]
and consequently 
\[
 d\le\int_{r-d}^r F(x)\left(1+\frac{cU(r)}{U(x)^2}\right)\d x
 =(U(r)-U(r-d))\left(1+\frac{c}{U(r-d)}\right).
\]
By the intermediate value theorem, the function attains the value $d$ at some $v\in[r-d,r]$.

\paragraph{Part (ii).}
Suppose that $\lambda<1$ and $k(a+t)\le1$ for $t\ge d$. We need to show that
\(
 A_+-A_a\ge\lambda(B_+-B_a),
\)
or equivalently,
\[
 \lambda(B_+-B_a)-(A_+-A_a)\le0.
\]
We first rewrite the left-hand side as
\(
 (\lambda B_+-A_+)+(A_a-\lambda B_a).
\)

Since $B_a=A_a+(1-q)d$ by \eqref{eq:shifted-integrals} and $d=\mu\lambda$, we have
\begin{align*}
 A_a-\lambda B_a
 =(1-\lambda)A_a-(1-q)d\lambda=\int_0^d(1-\lambda)(d-t)f(r-t)\d t-(1-q)\mu\lambda^2.
\end{align*}
Moreover
\begin{align*}
 B_+=\int_d^r F(r-x)k(a+x)\d x=\int_d^r\left(\int_x^r f(r-t)\d t\right)k(a+x)\d x=\int_d^r\left(\int_d^t k(a+x)\d x\right)f(r-t)\d t.
\end{align*}
Combining these identities with the expression for $A_+$ in \eqref{eq:shifted-integrals} gives
\[
 \lambda(B_+-B_a)-(A_+-A_a)=\int_0^r\Psi(t)f(r-t)\d t-(1-q)\mu\lambda^2,
\]
where
\[
 \Psi(t)=
 \begin{cases}
 (1-\lambda)(d-t), &0<t<d,\\
 \lambda\int_d^t k(a+x)\d x-(t-d)k(a+t),&d\le t<r.
 \end{cases}
\]
Thus, to show that $\lambda(B_+-B_a)-(A_+-A_a)\le0$, it remains to show that
\[
 \int_0^r\Psi(t)f(r-t)\d t\le(1-q)\mu\lambda^2,
\]
or equivalently
\[
 \int_0^r\frac{\Psi(t)}{\lambda^2}f(r-t)\d t\le(1-q)\mu.
\]
Since $d=\mu\lambda$ and $0<\lambda<1$, we have $0<d<\mu<r$. To bound the integral, we first show that for $0<t<r$,
\begin{equation}\label{eq:psi-bound}
 \frac{\Psi(t)}{\lambda^2}
 \le(1-\lambda)(t-\mu)+\frac{(t-\mu)^2}{\mu}\big(\lambda^2+R(t)\big),
\end{equation}
where, with $y=(\mu-d)/(\mu-t)$ for $0<t<d$,
\[
 R(t)=
 \begin{cases}
 1-\lambda^2+(1-y)(y-\lambda^2)_+/\lambda^2,&0<t<d,\\
 \lambda^2(\mu^2/t^2-1),&d\le t<\mu,\\
 0,&\mu\le t<r.
 \end{cases}
\]
We consider the two cases in the definition of $\Psi$.
\begin{enumerate}[\itshape{Case} 1.]
\item \textit{$0<t<d$.} Here $\Psi(t)=(1-\lambda)(d-t)$. Since $y=(1-\lambda)\mu/(\mu-t)$ and $1-y=(d-t)/(\mu-t)>0$,
\begin{align*}
 \frac{\mu}{(\mu-t)^2}\left(\frac{\Psi(t)}{\lambda^2}-(1-\lambda)(t-\mu)\right)
 &=y\left(1+\frac{1-y}{\lambda^2}\right)\\
 &=1+\frac{(1-y)(y-\lambda^2)}{\lambda^2}\\
 &\le1+\frac{(1-y)(y-\lambda^2)_+}{\lambda^2}\\
 &=\lambda^2+R(t).
\end{align*}
Multiplying by $(\mu-t)^2/\mu$ gives \eqref{eq:psi-bound}.

\item \textit{$d\le t<r$.} Here we need to bound the integral in the second expression for $\Psi(t)$. Let $u=t\sqrt{k(a+t)}$. For $d\le x\le t$, we have $a+x\ge a+d=z$, so $k(a+x)\le1$ by assumption. Since $x^2k(a+x)$ is increasing and $k(a+d)=k(z)=1$, we have
\[
 d^2=d^2k(a+d)\le x^2k(a+x)\le t^2k(a+t)=u^2\le t^2.
\]
Thus $d\le u\le t$ and $k(a+x)\le\min\{1,u^2/x^2\}$. Since $u^2/x^2\ge1$ if and only if $x\le u$ on $[d,t]$, splitting the integral at $u$ gives
\begin{align*}
 \int_d^t k(a+x)\d x
 \le\int_d^t\min\{1,u^2/x^2\}\d x=2u-d-\frac{u^2}{t}.
\end{align*}
With $\beta=(1+\lambda)t-d>0$, we have
\begin{align*}
 \frac{\Psi(t)}{\lambda^2}
 &=\frac{1}{\lambda}\int_d^t k(a+x)\d x-\frac{(t-d)u^2}{\lambda^2t^2}\\
 &\le \frac{2u}{\lambda}-\mu-\frac{\beta u^2}{\lambda^2t^2}\\
 &\le \frac{t^2}{\beta}-\mu=(1-\lambda)(t-\mu)+\frac{\lambda^2(t-\mu)^2}{\beta}.
\end{align*}
To obtain \eqref{eq:psi-bound}, it suffices to show that $\mu\lambda^2/\beta\le\lambda^2+R(t)$.
\begin{enumerate}[(a)]
\item If $d\le t<\mu$, then $\mu\beta-t^2=(t-d)(\mu-t)\ge0$, so
\[
 \frac{\mu\lambda^2}{\beta}\le\frac{\mu^2\lambda^2}{t^2}=\lambda^2+R(t).
\]
\item If $\mu\le t<r$, then $\beta\ge(1+\lambda)\mu-d=\mu$, so
\[
 \frac{\mu\lambda^2}{\beta}\le\lambda^2=\lambda^2+R(t).
\]
\end{enumerate}
\end{enumerate}

We now integrate \eqref{eq:psi-bound} against $f(r-t)$ over $(0,r)$. The linear term integrates to zero since $U(r)=q\mu$. By Lemma \ref{lem:conditional-inequalities}(i) and (iii), using $F(r-t)\le q$,
\[
 \int_0^r \frac{\Psi(t)}{\lambda^2}f(r-t)\d t
 \le (1-q)\left(\mu\lambda^2+\int_0^\mu R(t)\d t\right).
\]
It remains to show that the integral of $R$ is at most $\mu(1-\lambda^2)$. Substituting $\d t=(\mu-d)y^{-2}\d y$ on $(0,d)$ gives
\begin{align*}
 \frac1\mu\int_0^\mu R(t)\d t
 &=\lambda(1-\lambda^2)+\lambda(1-\lambda)^2
 +\frac{1-\lambda}{\lambda^2}\int_{1-\lambda}^1(1-y)\frac{(y-\lambda^2)_+}{y^2}\d y.
\end{align*}
Thus it suffices to bound the last integral by $\lambda^2(1-\lambda)$. For $1-\lambda\le y\le1$,
\begin{align*}
 \frac{y-\lambda^2}{y^2}
 &=1-\lambda^2+(1-y)\left(\frac{1-\lambda^2}{y}-\frac{\lambda^2}{y^2}\right),\\
 \frac{1-\lambda^2}{y}-\frac{\lambda^2}{y^2}
 &=\frac{(1-\lambda)(1-\sqrt\lambda)^2}{y}
   +\frac{2\lambda}{y}\frac{1-\lambda}{\sqrt\lambda}-\frac{\lambda^2}{y^2}\\
 &\le(1-\sqrt\lambda)^2+\frac{(1-\lambda)^2}{\lambda}
 \le\frac{3(1-\lambda)^2}{2\lambda},
\end{align*}
where we used $y\ge1-\lambda$, $2uv-u^2\le v^2$ and $(1+\sqrt\lambda)^2\ge2\lambda$. The bound on $(y-\lambda^2)/y^2$ is positive, so
\[
 \int_{1-\lambda}^1(1-y)\frac{(y-\lambda^2)_+}{y^2}\d y
 \le(1-\lambda^2)\frac{\lambda^2}{2}
 +\frac{3(1-\lambda)^2}{2\lambda}\frac{\lambda^3}{3}
 =\lambda^2(1-\lambda).
\]
This proves part (ii).
\end{proof}

\subsection{Proof of Lemma \ref{lem:pool}}\label{sec:pool}
\begin{proof}
Let $\ell_j=\operatorname{ess\ inf}Y_j$ for $j\in[k]$ and $\ell=\sum_{j=1}^k\ell_j$. If $s\le\ell$, then $(s-Y)_+=0$ almost surely and $F_Y(s)=0$ since $Y$ has a density, so both inequalities hold. For $s>\ell$, replacing each $Y_j$ by $Y_j-\ell_j$ and $s$ by $s-\ell$ leaves both inequalities unchanged. By the same argument as in the proof of Lemma \ref{lem:icstar-shift}, each $Y_j-\ell_j$ belongs to $\IC$ and has a log-concave distribution function. Thus we may assume without loss of generality that $\operatorname{ess\ inf}Y_j=0$ for all $j\in[k]$.

We use induction. For $k=1$, $Y=Y_1\in\IC$, so $sf(s)\le\bar F(s)$ for every $s>0$ by \eqref{eq:ic-tail}. Since $Y\ge0$, we have
\[
 0\le(s-Y)_+\le s\one_{\{Y<s\}}
 \qquad\text{and}\qquad
 (s-Y)_+^2\le s(s-Y)_+.
\]
Taking expectations gives
\begin{align*}
 U(s)&=\E[(s-Y)_+]\le s\p(Y<s)=sF(s),\\
 V(s)&=\E[(s-Y)_+^2]\le s\E[(s-Y)_+]=sU(s),
\end{align*}
where $\p(Y<s)=F(s)$ by continuity of $F$. Recall that $U'=F$, $V'=2U$ and $F'=f$. Hence
\[
 fU\le sfF\le F\bar F,\qquad
 (U^2-F^2V)'=2F(U\bar F-fV)\ge 2FU(\bar F-sf)\ge0.
\]
 The bound $fU\le F\bar F$ proves (ii). Since $U(0)=V(0)=0$, the derivative bound gives $U(s)^2- F(s)^2V(s)\ge U(0)^2- F(0)^2V(0)=0$, which proves (i).

Suppose that (i) and (ii) hold for every $s>0$ and every sum $Y=\sum_{j=1}^k Y_j$ of independent risks $Y_1,\dots,Y_k\in\IC$ with log-concave distribution functions and $\operatorname{ess\ inf}Y_j=0$ for all $j\in[k]$. Fix such a sum $Y$. Let $X\in\IC$ be independent of $(Y_1,\dots,Y_k)$, with $F_X$ log-concave and $\operatorname{ess\ inf}X=0$. We prove (i) and (ii) for $Y+X$.

Fix $s>0$ and take $f(x)=0$ for $x\le0$. Conditioning on $X$ gives
\begin{align*}
 F_{Y+X}(s)&=\E[F(s-X)],& f_{Y+X}(s)&=\E[f(s-X)],\\
 \E[(s-Y-X)_+]&=\E[U(s-X)],& \E[(s-Y-X)_+^2]&=\E[V(s-X)].
\end{align*}
Thus we need to show that
\begin{equation}\label{eq:direct-goals}
 \begin{aligned}
 \E[F(s-X)]\sqrt{\E[V(s-X)]}&\le\E[U(s-X)],\\
 \E[f(s-X)]\E[U(s-X)]&\le\E[F(s-X)]\big(1-\E[F(s-X)]\big).
 \end{aligned}
\end{equation}

\paragraph{Reduction to Pareto risks.}
To prove \eqref{eq:direct-goals}, we will show that it suffices to consider a Pareto Type I risk $X$ with tail index one and arbitrary scale $c>0$.

Let $q=F(s)$, $\mu=U(s)/q$ and $p=(1-q)/q$. We first show that the following inequalities imply \eqref{eq:direct-goals} for any $X\in\IC$ independent of $Y$.
\begin{equation}\label{eq:pareto-goals}
 \begin{aligned}
 \big(\mu\E[F(s-X)]\big)^2+q^2\E[V(s-X)]&\le 2q\mu\E[U(s-X)],\\
 \mu\E[f(s-X)]&\le \E[\bar F(s-X)]+\frac{p}{\mu}\E[\mu F(s-X)-U(s-X)].
 \end{aligned}
\end{equation}
Indeed, 
\begin{align*}
 2q\mu\E[F(s-X)]\sqrt{\E[V(s-X)]}\le \big(\mu\E[F(s-X)]\big)^2+q^2\E[V(s-X)]\le 2q\mu\E[U(s-X)].
\end{align*}
This gives the first inequality in \eqref{eq:direct-goals}.
To prove the second inequality in \eqref{eq:direct-goals}, by Lemma \ref{lem:conditional-monotonicity}, for $0\le t<s$,
\[
 \frac{U(s-t)}{F(s-t)}\le\frac{U(s)}{F(s)}=\mu.
\]
Since $U(s-t)=F(s-t)=0$ for $t\ge s$, we have $0\le U(s-t)\le\mu F(s-t)\le\mu q$ for all $t\ge0$. Taking $t=X$ and then taking expectations gives
\[
 \frac{p}{\mu}\E[U(s-X)]\le pq=1-q\le 1-\E[F(s-X)]=\E[\bar F(s-X)].
\]
Since $\mu F(s-X)-U(s-X)\ge0$, we obtain
\begin{align*}
 \mu\E[f(s-X)]\E[U(s-X)]
 &\le \E[\bar F(s-X)]\E[U(s-X)]\\
 &\quad+\frac{p}{\mu}\E[U(s-X)]\E[\mu F(s-X)-U(s-X)]\\
 &\le \E[\bar F(s-X)]\big(\E[U(s-X)]+\E[\mu F(s-X)-U(s-X)]\big)\\
 &=\mu\E[F(s-X)]\big(1-\E[F(s-X)]\big).
\end{align*}
This gives \eqref{eq:direct-goals}.

By \citet[Theorem 1]{MCL}, since $X\in\IC$, we have $X\laweq CP$, where $C$ is a positive random variable independent of $P$ and $P$ follows the standard Pareto Type I distribution with tail index one. Its distribution function is $F_P(x)=0$ for $x<1$ and $F_P(x)=1-1/x$ for $x\ge1$.
Since $X$ is independent of $Y$, we may take $(C,P)$ independent of $Y$. For each $c>0$, let $X_c=cP$, which has density $f_{X_c}(t)=ct^{-2}\one_{\{t\ge c\}}$ for $t>0$.

Suppose that \eqref{eq:pareto-goals} holds for $X_c$ for every $c>0$. Thus Jensen's inequality and the first inequality in \eqref{eq:pareto-goals} give
\[
 \resizebox{\linewidth}{!}{$\displaystyle
 \big(\mu\E[F(s-X)]\big)^2+q^2\E[V(s-X)]
 \le\E\left[\big(\mu\E[F(s-CP)\mid C]\big)^2+q^2\E[V(s-CP)\mid C]\right]
 \le 2q\mu\E[U(s-X)].
 $}
\]
Similarly, the second inequality in \eqref{eq:pareto-goals} gives
\[
 \mu\E[f(s-X)]=\mu\E\big[\E[f(s-CP)\mid C]\big]
 \le\E[\bar F(s-X)]+\frac{p}{\mu}\E[\mu F(s-X)-U(s-X)].
\]

If $c\ge s$, then $X_c\ge s$ almost surely, so $F(s-X_c)=f(s-X_c)=U(s-X_c)=V(s-X_c)=0$ and \eqref{eq:pareto-goals} holds. It remains to consider $0<c<s$.

\paragraph{Part (i).}
We prove the first inequality in \eqref{eq:pareto-goals}. Since $F(s-t)=\int_t^s f(s-x)\d x$ for $0<t<s$, changing the order of integration gives
\begin{align*}
 \E[F(s-X_c)]&=c\int_c^s\frac{F(s-t)}{t^2}\d t=\int_c^s\left(\int_c^x\frac{c}{t^2}\d t\right)f(s-x)\d x
 =\int_0^s(1-c/x)_+f(s-x)\d x.
\end{align*}
The density $f(s-x)/q$ on $(0,s)$ is that of $s-Y$ conditional on $Y<s$, with mean $\mu$. Since $x\mapsto x$ and $x\mapsto(1-c/x)_+$ are increasing on $(0,s)$, Chebyshev's integral inequality gives
\begin{align*}
 \int_0^s x(1-c/x)_+\frac{f(s-x)}{q}\d x
 &\ge \int_0^s x\frac{f(s-x)}{q}\d x
 \int_0^s (1-c/x)_+\frac{f(s-x)}{q}\d x\\
 &=\frac{\mu}{q}\E[F(s-X_c)].
\end{align*}
Multiplying by $q$, using $x(1-c/x)_+=(x-c)_+$ for $x>0$ and substituting $y=s-x$, we obtain
\begin{align*}
 \mu\E[F(s-X_c)]&\le\int_0^s x(1-c/x)_+f(s-x)\d x
 =\int_c^s(x-c)f(s-x)\d x\\
 &=\int_0^{s-c}(s-c-y)f(y)\d y
 =\E[(s-c-Y)_+]=U(s-c),
\end{align*}
so
\begin{equation}\label{eq:pareto-mean-bound}
 \mu\E[F(s-X_c)]\le U(s-c)\le\mu F(s-c),
\end{equation}
where the last inequality follows by taking $t=c$ in the bound $U(s-t)\le\mu F(s-t)$ obtained above from Lemma \ref{lem:conditional-monotonicity}. As $\E[F(s-X_c)]=c\int_c^s F(s-t)t^{-2}\d t$, we have
\[
 \frac{\d}{\d c}\E[F(s-X_c)]=\int_c^s\frac{F(s-t)}{t^2}\d t-c\frac{F(s-c)}{c^2}=\frac{\E[F(s-X_c)]-F(s-c)}{c}.
\]
Since $x\mapsto 2\mu F(s-c)x-x^2$ is increasing for $x\le\mu F(s-c)$, we obtain, using \eqref{eq:pareto-mean-bound},
\begin{align*}
 -\frac{\d}{\d c}\left(\frac{\big(\mu\E[F(s-X_c)]\big)^2}{c}\right)
 &=\frac{\mu^2}{c^2}\E[F(s-X_c)]\left(\E[F(s-X_c)]-2c\frac{\d}{\d c}\E[F(s-X_c)]\right)\\
 &=\frac{2\mu F(s-c)\mu\E[F(s-X_c)]-\big(\mu\E[F(s-X_c)]\big)^2}{c^2}\\
 &\le\frac{2\mu F(s-c)U(s-c)-U(s-c)^2}{c^2}.
\end{align*}

By the induction hypothesis, Lemma \ref{lem:pool} holds for $Y=\sum_{j=1}^k Y_j$. Then, for $0<t<s$, we have
\[
 F(s-t)^2V(s-t)\le U(s-t)^2
 \qquad\text{and}\qquad
 V(s)\le\frac{U(s)^2}{F(s)^2}=\mu^2.
\]
By Lemma \ref{lem:conditional-monotonicity},
\[
 \frac{V(s-t)}{U(s-t)}\le\frac{V(s)}{U(s)}
 \le\frac{\mu^2}{q\mu}=\frac{\mu}{q}.
\]
Thus $V(s-t)\le\mu U(s-t)/q$, and since $q^2-F(s-t)^2\ge0$, we have
\begin{equation}\label{eq:pool-weighted-moment}
\begin{aligned}
 q^2V(s-t)
 &=F(s-t)^2V(s-t)+\big(q^2-F(s-t)^2\big)V(s-t)\\
 &\le U(s-t)^2+\frac{\mu}{q}\big(q^2-F(s-t)^2\big)U(s-t)\\
 &=U(s-t)^2+\frac{\mu}{q}\big(q-F(s-t)\big)\big(q+F(s-t)\big)U(s-t)\\
 &\le U(s-t)^2+2\mu\big(q-F(s-t)\big)U(s-t).
\end{aligned}
\end{equation}
In the first inequality of \eqref{eq:pool-weighted-moment}, we use $F(s-t)^2V(s-t)\le U(s-t)^2$ from Lemma \ref{lem:pool}(i) for $Y$ at $s-t$.  The last inequality uses $q+F(s-t)\le2q$.

For $c<t<s$, by \eqref{eq:pareto-mean-bound},
\begin{equation}\label{eq:pareto-scale-derivative}
 -\frac{\d}{\d t}\left(\frac{\big(\mu\E[F(s-X_t)]\big)^2}{t}\right)
 \le\frac{2\mu F(s-t)U(s-t)-U(s-t)^2}{t^2}.
\end{equation}
Rearranging \eqref{eq:pool-weighted-moment} gives
\begin{equation}\label{eq:pareto-integrand-comparison}
 2\mu F(s-t)U(s-t)-U(s-t)^2
 \le 2q\mu U(s-t)-q^2V(s-t).
\end{equation}
We multiply \eqref{eq:pareto-scale-derivative} by $c$ and \eqref{eq:pareto-integrand-comparison} by $c/t^2$ and integrate both inequalities over $(c,s)$. Since $\E[F(s-X_s)]=0$, we obtain
\begin{align*}
 \big(\mu\E[F(s-X_c)]\big)^2
 &=-c\int_c^s\frac{\d}{\d t}\left(\frac{\big(\mu\E[F(s-X_t)]\big)^2}{t}\right)\d t\\
 &\le c\int_c^s\big(2\mu F(s-t)U(s-t)-U(s-t)^2\big)\frac{\d t}{t^2}\\
 &\le c\int_c^s\big(2q\mu U(s-t)-q^2V(s-t)\big)\frac{\d t}{t^2}\\
 &=2q\mu\E[U(s-X_c)]-q^2\E[V(s-X_c)].
\end{align*}
This proves the first inequality in \eqref{eq:pareto-goals} for $X_c$.

\paragraph{Part (ii).}
To prove the second inequality in \eqref{eq:pareto-goals} for $X_c$, we write both sides as integrals. Since $F'=f$ and $U'=F$ on $(0,s)$ and $F(0)=U(0)=0$, integration by parts gives
\begin{align*}
 \int_c^s\frac{f(s-t)}{t}\d t
 &=\frac{F(s-c)}{c}-\int_c^s\frac{F(s-t)}{t^2}\d t
 =\frac{F(s-c)-\E[F(s-X_c)]}{c},\\
 \int_c^s\frac{F(s-t)}{t}\d t
 &=\frac{U(s-c)}{c}-\int_c^s\frac{U(s-t)}{t^2}\d t
 =\frac{U(s-c)-\E[U(s-X_c)]}{c}.
\end{align*}
Consequently,
\begin{align*}
 \mu\E[f(s-X_c)]-\E[\bar F(s-X_c)]
 &=c\int_c^s\frac{(\mu-t)f(s-t)}{t^2}\d t-\bar F(s-c),\\
 \E[\mu F(s-X_c)-U(s-X_c)]
 &=c\int_c^s(\mu+t)\frac{F(s-t)}{t^2}\d t-U(s-c).
\end{align*}
Thus the second inequality in \eqref{eq:pareto-goals} for $X_c$ is equivalent to
\begin{equation}\label{eq:direct-int}
 \int_c^s\frac{(\mu-t)f(s-t)}{t^2}\d t
 \le\frac{\bar F(s-c)-pU(s-c)/\mu}{c}
 +p\int_c^s\left(1+\frac{t}{\mu}\right)\frac{F(s-t)}{t^2}\d t.
\end{equation}
By \eqref{eq:pareto-mean-bound}, $F(s-c)+pU(s-c)/\mu\le(1+p)F(s-c)\le(1+p)q=1$. Thus the right-hand side of \eqref{eq:direct-int} is nonnegative. If $c\ge\mu$, the left-hand side is nonpositive, proving \eqref{eq:direct-int}.

Suppose that $0<c<\mu$. Since $U(s)=q\mu$, we have $1-q=pq=pU(s)/\mu$. Using $U(s)-U(s-c)=\int_0^c F(s-t)\d t$, we obtain
\begin{equation}
\begin{aligned}
 \frac{\bar F(s-c)-pU(s-c)/\mu}{c}
 &=\frac{q-F(s-c)}{c}+\frac{1-q}{c}-\frac{p}{\mu c}U(s-c)\\
 &=\frac{q-F(s-c)}{c}+\frac{p}{\mu c}\big(U(s)-U(s-c)\big)\\
 &=\frac{q-F(s-c)}{c}+\frac{p}{\mu c}\int_0^c F(s-t)\d t\\
 &\ge\frac{q-F(s-c)+pF(s-c)}{\mu}
 \ge\frac{\min(q,1-q)}{\mu},
\end{aligned}
\end{equation}
where the last inequality follows from $0\le F(s-c)\le q$ and $pq=1-q$.

Since $\int_0^s(\mu-t)f(s-t)\d t=0$ and $c\le\mu$, we have $\int_c^s(\mu-t)f(s-t)\d t\le0$. Hence
\begin{equation}
 \int_c^s\frac{(\mu-t)f(s-t)}{t^2}\d t
 \le\int_c^s(\mu-t)\left(\frac1{t^2}-\frac1{\mu^2}\right)f(s-t)\d t.
\end{equation}
By assumption, for $c<t<\mu$, Lemma \ref{lem:conditional-inequalities}(iii) gives
\begin{equation}
\begin{aligned}
 (\mu-t)\left(\frac1{t^2}-\frac1{\mu^2}\right)f(s-t)
 =\left(1+\frac t\mu\right)\frac{(\mu-t)^2f(s-t)}{\mu t^2}\le p\left(1+\frac t\mu\right)\frac{F(s-t)}{t^2}.
\end{aligned}
\end{equation}
To prove \eqref{eq:direct-int}, it suffices to show that
\begin{equation*}
 \int_\mu^s(\mu-t)\left(\frac1{t^2}-\frac1{\mu^2}\right)f(s-t)\d t
 \le\frac{\min(q,1-q)}{\mu}
 +p\int_\mu^s\left(1+\frac{t}{\mu}\right)\frac{F(s-t)}{t^2}\d t.
\end{equation*}
Multiplying both sides by $\mu^2$ gives the equivalent inequality
\begin{equation*}
 \int_\mu^s(t-\mu)\left(1-\frac{\mu^2}{t^2}\right)f(s-t)\d t
 \le\mu\min(q,1-q)
 +p\mu^2\int_\mu^s\left(1+\frac{t}{\mu}\right)\frac{F(s-t)}{t^2}\d t.
\end{equation*}
Since the last term is nonnegative, it suffices to prove the stronger inequality
\begin{equation}\label{eq:pareto-tail}
 \int_\mu^s(t-\mu)\left(1-\frac{\mu^2}{t^2}\right)f(s-t)\d t
 \le\mu\min(q,1-q).
\end{equation}
For $t\ge\mu$, $(t-\mu)(1-\mu^2/t^2)\le t$, so
\begin{equation}
 \int_\mu^s(t-\mu)\left(1-\frac{\mu^2}{t^2}\right)f(s-t)\d t
 \le\int_0^s t f(s-t)\d t=q\mu.
\end{equation}

It remains to show the left-hand side of \eqref{eq:pareto-tail} is bounded by $(1-q)\mu$. Let $u=U(s-\mu)=\int_\mu^s(t-\mu)f(s-t)\d t$ and $b=(1-q)\mu$. Since $1-\mu^2/t^2=(1+\mu/t)(t-\mu)/t\le2(t-\mu)/t$ for $t\ge\mu$, it suffices to show that
\begin{equation}\label{eq:pareto-tail-reduced}
 2\int_\mu^s\frac{(t-\mu)^2}{t}f(s-t)\d t\le b.
\end{equation}

The Cauchy--Schwarz inequality gives, for $t>\mu$,
\[
 (u+b)^2=\left(\frac{u}{\sqrt{\mu}}\sqrt{\mu}+\frac{b}{\sqrt{t-\mu}}\sqrt{t-\mu}\right)^2\le\left(\frac{u^2}{\mu}+\frac{b^2}{t-\mu}\right)\big(\mu+(t-\mu)\big)=t\left(\frac{u^2}{\mu}+\frac{b^2}{t-\mu}\right).
\]
Then 
\begin{equation}\label{eq:pareto-tail-moments}
\begin{aligned}
 &2(u+b)^2\int_\mu^s\frac{(t-\mu)^2}{t}f(s-t)\d t\\
 &\le 2\int_\mu^s\left(\frac{u^2}{\mu}(t-\mu)^2+b^2(t-\mu)\right)f(s-t)\d t\\
 &=\frac{2u^2}{\mu}V(s-\mu)+2b^2u.
\end{aligned}
\end{equation}

By \eqref{eq:pareto-tail-moments}, to prove \eqref{eq:pareto-tail-reduced} it suffices to show that
\(
 2u^2V(s-\mu)/{\mu}+2b^2u\le b(u+b)^2.
\)
To this end, we show that
\[
 \frac{2u^2}{\mu}V(s-\mu)\le\frac b2(u+b)^2
 \qquad\text{and}\qquad
 2b^2u\le\frac b2(u+b)^2,
\]
where the latter follows from $4bu\le(u+b)^2$. For the first inequality, Lemma \ref{lem:conditional-inequalities}(ii) gives $\sqrt{V(s-\mu)}-u\le b$, so
\[
 \frac{2u^2}{\mu}V(s-\mu)\le\frac{2u^2}{\mu}(u+b)^2.
\]
It therefore suffices to show that $4u^2\le b\mu$. Since $\int_0^s(t-\mu)f(s-t)\d t=0$, we have
\[
 \int_0^\mu(\mu-t)f(s-t)\d t=\int_\mu^s(t-\mu)f(s-t)\d t=u.
\]
Therefore,
\begin{align*}
 \int_0^s|t-\mu|f(s-t)\d t
 =\int_0^\mu(\mu-t)f(s-t)\d t+\int_\mu^s(t-\mu)f(s-t)\d t=2u.
\end{align*}
The Cauchy--Schwarz inequality and Lemma \ref{lem:conditional-inequalities}(i) then give
\begin{equation}
\begin{aligned}
 4u^2
 &=\left(\int_0^s|t-\mu|f(s-t)\d t\right)^2\\
 &=\left(\int_0^s|t-\mu|\sqrt{f(s-t)}\sqrt{f(s-t)}\d t\right)^2\\
 &\le\int_0^s(t-\mu)^2f(s-t)\d t\int_0^s f(s-t)\d t\\
 &=q\int_0^s(t-\mu)^2f(s-t)\d t\\
 &\le q(1-q)\mu^2\le b\mu.
\end{aligned}
\end{equation}
This completes the induction.
\end{proof}

\makeatletter
\renewcommand{\@seccntformat}[1]{\appendixname\space\csname the#1\endcsname.\quad}
\section{Simulation of CMRS}
\label{app:sim}
\let\@seccntformat\cmrs@seccntformat
\makeatother

Participant $i$'s CMRS allocation is $m_i(S_{\boldsymbol a})=\E[a_iX_i\mid S_{\boldsymbol a}]$ for $i\in[n]$. Following Example 4.14 of \cite{F25}, we estimate $m_i(S_{\boldsymbol a})$ from simulated losses. Denote by $(X^r_1,\dots,X^r_n)$ the $r$-th simulation of $(X_1,\dots,X_n)$ for all $r\in[R]$, where $R=10^8$ is the number of independent realizations of $(X_1,\dots,X_n)$. Let $S_{\boldsymbol a}^r=\sum_{i=1}^na_iX^r_i$ be the total loss in the $r$-th simulated path. We estimate $m_i(S_{\boldsymbol a}^r)$ by local averaging over a symmetric window with one-sided bandwidth $h=0.02$: for $i\in[n]$ and $r\in[R]$,
\[
\hat m_i(S_{\boldsymbol a}^r)=\frac{\sum_{\ell=1}^R a_iX_i^\ell \id_{\{S_{\boldsymbol a}^r-h\le S_{\boldsymbol a}^\ell\le S_{\boldsymbol a}^r+h\}}}{\sum_{\ell=1}^R \id_{\{S_{\boldsymbol a}^r-h\le S_{\boldsymbol a}^\ell\le S_{\boldsymbol a}^r+h\}}}.
\]
A sample of estimated CMRS allocations $m_i(S_{\boldsymbol a})$ is thus $(\hat m_i(S_{\boldsymbol a}^1),\dots,\hat m_i(S_{\boldsymbol a}^R))$. For each probability level $p\in[0.1,0.9]$ with a step size of $0.01$, we take the $p$-quantile of the sample as the estimate of $\VaR_p(m_i(S_{\boldsymbol a}))$.

\begingroup
\hypersetup{urlcolor=black}

\endgroup
\end{document}